\documentclass[a4paper,11pt]{article}
\usepackage[utf8]{inputenc}

\usepackage{jheppub}
\usepackage{lineno}
\usepackage{physics}
\usepackage{pgfplots}
\pgfplotsset{compat=1.16}
\usetikzlibrary{patterns}
\usepackage{placeins}
\usepackage[UKenglish]{babel}

\usepackage{placeins}
\usepackage{amsfonts}
\usepackage{tikz}
\tikzset{node distance=2cm, auto}
\usepackage{tensor}
\usepackage{amsmath}
\numberwithin{equation}{section}
\usepackage{cancel}

\usepackage{lmodern}
\usepackage[T1]{fontenc}

\usepackage{mathtools}
\usepackage{float}
\usepackage{enumerate}

\usepackage{amsmath}
\usepackage{listings}     
\usepackage{float}
\usepackage{lmodern}
\usepackage[T1]{fontenc}
\usepackage{booktabs}
\usepackage{graphicx}
\usepackage{subcaption}
\usepackage{mathtools}
\usepackage{multicol}

\usepackage{physics}
\usepackage{amssymb}
\usepackage{cleveref}
\crefrangeformat{equation}{eqs.~(#3#1#4)--(#5#2#6)}
\hypersetup{
  colorlinks   = true, 
  urlcolor     = blue,
  linkcolor    = black,
  citecolor   = blue
}

\usepackage{amsthm}

\title{\boldmath
Revisiting the greybody factor of near-extremal black holes: Heun analysis and Schwarzian corrections}

\author{Giulio Bonelli,}
\author{Gorka Prieto-Varela,}
\author{Alessandro Tanzini}

\affiliation{SISSA, via Bonomea 265, 34136 Trieste, Italy}
\affiliation{INFN, Sezione di Trieste, via Valerio 2, 34127 Trieste, Italy}
\affiliation{IGAP, via Beirut 2, 34151 Trieste, Italy}

\emailAdd{bonelli@sissa.it}
\emailAdd{gprietov@sissa.it}
\emailAdd{tanzini@sissa.it}
\abstract{
We revisit the calculation of greybody factors of four-dimensional black holes by studying the corrections on the frequency of the perturbation which arise by solving the full Heun connection problem. We investigate moreover the quantum dynamics in the near-horizon regime by using Schwarzian theory and propose the corrections in the frequency as an effective anomalous contribution to the scaling dimension of the boundary operator. We find that, as expected, quantum corrections are relevant in the superradiant regime, while Heun ones are dominant for higher frequencies, where the hypergeometric approximation breaks down. We illustrate the method by studying in detail the Reissner–Nordstr\"om black hole.
}

\usepackage{etoc}

\makeatletter
\renewcommand{\@fpheader}{\\ \hfill\\}
\makeatother

\begin{document}
\maketitle
\newpage
\section{Introduction}

Black hole evaporation remains one of the most profound phenomena connecting general relativity, quantum field theory, and statistical mechanics. Since Hawking's discovery that black holes radiate thermally \cite{Hawking:1975vcx}, understanding the microscopic origin of this radiation has become one of the central challenges in quantum gravity. Although Hawking radiation is universal at leading semiclassical order, the spectrum observed at asymptotic infinity is modified by the scattering of fields in the curved geometry surrounding the black hole. These modifications are encoded in the greybody factors, which describe the probability that an emitted particle escapes to infinity rather than being reflected back towards the horizon. Consequently, greybody factors contain valuable information about both the classical geometry and the quantum structure of black holes. For a recent review on BH greybody factors, see \cite{Konoplya:2026qql}.

Near-extremal black holes provide an especially attractive setting for investigating these questions. In this regime, the near-horizon geometry develops a long $\mathrm{AdS}_2$ throat whose low-energy dynamics is governed by an approximate conformal symmetry and is effectively described by Schwarzian quantum mechanics~\cite{maldacena2016conformalsymmetrybreakingdimensional,Iliesiu_2021}. This framework has led to significant progress in understanding the thermodynamics and microscopic dynamics of near-extremal black holes~\cite{brown2024evaporationchargedblackholes,Emparan:2026glk}, including logarithmic temperature corrections to entropy~\cite{Iliesiu_2021,LogTIMT,RNLogT2023BS,RNLogT2023BSS,LogTKSST,LogTRRT,Maulik:2024dwq,LogTKLT,LogTKMRRT,LogTMMMR,LogTBCST}. 

At the same time, exact studies of black hole perturbations have revealed that the wave equations governing scalar, electromagnetic, and gravitational perturbations can be formulated in terms of confluent Heun equations \cite{Batic:2007it}, whose monodromy structure is naturally related to two-dimensional conformal field theory and supersymmetric gauge theories 
\cite{aminov2020blackholequasinormalmodes,Bonelli:2021uvf,Bonelli:2022ten, Bianchi_2022}.
These methods have been used to study thermal corrections to near-extremal black hole entropy in the full four-dimensional geometry \cite{Arnaudo:2024rhv,Arnaudo:2024bbd,Arnaudo:2025btb}, providing a non-trivial check of the near-horizon analysis.

These recent developments have considerably advanced our understanding of black hole scattering and evaporation. Quantum corrections to greybody factors have been investigated for near-extremal Reissner–Nordstr\"om (RN) and Kerr black holes using the Schwarzian description of the near-horizon region, demonstrating that quantum gravitational effects can significantly modify the absorption and emission probabilities depending on the spin, charge, and angular momentum of the perturbing field. This was studied by considering quantum corrections to the greybody factor computed via asymptotic matching of approximate hypergeometric solutions to the perturbation problem \cite{Emparan:2025sao,Emparan:2025qqf,brown2024evaporationchargedblackholes,rakic2025evaporationnearextremalblackholes} and in \cite{Maulik:2025hax,Betzios:2025sct,Luo:2026epp} by inspecting the Heun connection formulae in the hypergeometric approximation.  

In this paper we consider the problem of computing the quantum-corrected greybody factor using the exact formula for the radiation field obtained through the full Heun connection coefficients.
A new insight coming from this approach to black hole perturbation theory is that the expansion in partial waves of the gravitational perturbation in the intermediate region implies frequency-dependent corrections to the angular momentum $l$. This produces a formal logarithmic scaling of the wave coefficients with the matching point position, which is resummed in the Heun characteristic exponent, see subsection~\ref{sec:classicalRG}. By comparing with the effective field theory approach to gravity, this is interpreted as the renormalisation of the angular momentum of the perturbation due to the emission of soft gravitons \cite{Bautista:2023sdf,Ivanov:2024sds,Ivanov:2025ozg}, and it affects the analysis of the quantum corrections in the near-extremal limit. From a complementary perspective, one can interpret the logarithmic scaling with the matching point as a Wilsonian renormalisation group (RG) running, where integrating out exterior regions of space-time up to a radial cut-off surface produces effective couplings that depend on the scale introduced by the position of the surface~\cite{Faulkner_2011}. In our setup, the conformal dimension of the operator appearing in the Schwarzian description gets modified by these corrections, due to the direct correspondence between the four-dimensional scattering problem and the effective one-dimensional quantum mechanics. We elaborate on this point in subsection~\ref{sec:SchwarzianRG}. 
The main consequence of this $\omega$-dependence is that, while in the window of frequencies below the superradiant bound there are no major differences with respect to the previous results, see figure~\ref{fig:base_superradiance}, above this bound the Heun corrections become important, leading both the greybody factor to significantly different values. In particular, the leading hypergeometric approximation for high frequencies would lead to unphysical behaviour, see for example figure~\ref{fig:base_above_superradiance}.
We also notice 
that the dimension of the perturbing operator acquires an imaginary part at an $\omega$-dependent threshold, which reduces in the $\omega\to 0$ limit to the one known for Schwinger pair production \cite{Pioline:2005pf,Bredberg_2010,Chen_2017}, see the discussion around \cref{eq:BFboundRB}. 
For $\omega\neq 0$ this is rather to be seen as an effect of renormalised angular momentum of the perturbation\footnote{We thank R. Emparan for discussion on this point.} as mentioned above. Here we focus on the study of the quantum-corrected greybody factor leaving a quantitative study of the Schwinger pair production rate to later investigation.\footnote{See also \cite{Rakic:2026bev} for a recent discussion of the topic in the large-charge limit.}

Our analysis confirms the validity of the hypergeometric approximation for the study of quantum corrections while displays its breaking at higher values of the frequency of the perturbation.

In section~\ref{sec:greybodyRN} of this paper, we study the propagation of a massive charged scalar field in the background of a near-extremal Reissner–Nordstr\"om black hole, obtain the classical expression for the greybody factor in terms of the connection coefficients of the confluent Heun equation and discuss the effective $\omega$-dependent angular momentum arising from this analysis.

In section~\ref{sec:SchwarzianFull}, we perform the computation of the greybody factor using the perturbed Schwarzian quantum mechanics as the effective theory governing the light degrees of freedom of near-extremal black holes. We discuss the interpretation of $\omega$-dependent scaling dimension of the Schwarzian operator as an effective anomalous scaling under reparametrization of the boundary. We fix the overall normalization by imposing that the result reduces to the semiclassical Hawking emission rate in the appropriate limit. This allows us to determine the correct normalization of the quantum theory and to obtain quantum-corrected greybody factors incorporating the full Heun data.

In section~\ref{sec:plots}, we compare the Heun results with the standard hypergeometric approximation
both for semiclassical and quantum rates. The Heun results are expressed in terms of the Nekrasov--Shatashvili (NS) free energy~\cite{NEKRASOV_2010} of an auxiliary supersymmetric gauge theory, which is given as an instanton series (see~\cref{eq:Fseries}). For convergence results for the underlying Nekrasov partition functions as series in the instanton counting parameter, see~\cite{ABTNekrasovConvergence}. Throughout this work, we denote by ``instanton corrections'' the higher-order contributions in this expansion and they should not be confused with additional nonperturbative gravitational effects. We quantify the importance of including these corrections by truncating both the connection coefficients and the $a$-period at different instanton orders. This allows us to identify the parameter regimes in which these effects become significant. 

Our results reveal a clear distinction between the regimes in which quantum and instanton corrections are most relevant. We find that at low frequencies quantum corrections can significantly modify the reflection coefficient, while instanton corrections remain negligible. At higher frequencies, however, instanton corrections become increasingly important and can exceed the Schwarzian corrections, as demonstrated by the examples considered here. Although the relative hierarchy between quantum and instanton corrections depends on the exact mode and BH parameters, the growing separation between the Heun and hypergeometric results reveals the limitations of the latter approximation. This increasing importance of instanton corrections persists for different choices of the perturbation parameters and as the black hole approaches extremality. Our results thus provide a unified framework combining exact black hole perturbation theory with the Schwarzian description of near-extremal dynamics, clarifying the relative importance of quantum and instanton corrections to black hole scattering and evaporation.

In Appendix~\ref{appendix:potentialRN}, we provide the explicit expression for the potential governing scalar perturbations of the Reissner-Nordström black hole.

In Appendix~\ref{appendix:Heun_equation}, we recall the confluent Heun equation in its normal form. We also introduce the solutions with the normalizations used in this work, as well as the connection coefficients relating the solutions expanded around the different singular points.

In Appendix~\ref{appendix:CancellationPoles} we discuss in detail a technical aspect related to the implementation of Heun connection formulae in the black hole perturbation theory. The connection coefficients 
display apparent singularities, which, however, are cancelled upon a careful and consistent truncation of the expansion \cite{Bautista:2023sdf}. This is manifest in the gauge theory variables, which is the cleanest setting to handle the connection coefficients. 
The apparent poles of the connection coefficients arise in the region of parameters spanned by the physical quantities after substituting the gravitational dictionary. We explain the details of the cancellation of the residues in the gauge theory language, while implementing the gravitational counterpart in the main text.

In Appendix~\ref{appendix:F_and_a_3instanton} we include the explicit expressions for the instanton free energy $F$ and the parameter $a$, obtained perturbatively from the Matone relation, up to three instantons.

In Appendix~\ref{app:period_resummation}, we provide a resummed version of the $a$-period by reorganizing its instanton expansion into the monodromy invariant $\mathcal{C}=\cos(2\pi a)$. This resummation removes the poles in the $u$ parameter, allowing for the evaluation of the period in the entire physical range. We compare the results with a direct numerical computation and a continued-fraction result based on~\cite{Lisovyy_2021}, showing excellent agreement in both cases.

\acknowledgments
We are grateful to 
P. Betzios, M. Bianchi, R. Emparan, A. Fumagalli, A. Grassi, C. Iossa, F. Morales, O. Papadoulaki, and M. Rangamani
for useful discussions.
The research of G.B. and G.P.-V. is partly supported by the INFN Iniziativa Specifica ST\&FI.
The research of A.T. is partly supported by the INFN Iniziativa Specifica GAST, INdAM GNFM and the EU project Caligola (HORIZON-MSCA-2021-SE-01). AI was used for checking the typesetting of the manuscript, checking some formulas and drawing graphs.

\section{Classical scattering from Heun equations}\label{sec:greybodyRN}

Let us first briefly review the defining characteristics of the RN BH background. The line element is given by
\begin{equation}
    ds^2=-fdt^2+\frac{1}{f}dr^2+r^2(d\theta^2+\sin^2\theta d\phi^2),
    \label{eq:metricRN}
\end{equation}
where
\begin{equation}
    f=1-\frac{2M}{r}+\frac{Q^2}{r^2}.
\end{equation}

The two roots of $\Delta_{\rm{RN}}=r^2f$ will also be useful
\begin{equation}
    r_\pm=M\pm\sqrt{M^2-Q^2}.
\end{equation}

The black hole also generates a gauge potential that, in the static gauge, can be written as
\begin{equation}
    A=A_0dt,\hspace{.5cm}\mathrm{with}\hspace{.5cm}A_0=\frac{Q}{r}.
    \label{eq:gaugepotentialRN}
\end{equation}

We will also make use of the temperature of the horizon
\begin{equation}
    T_H=\frac{r_+-r_-}{4\pi r_+^2},
\end{equation}
and the electrostatic potential at the horizon
\begin{equation}
    \Phi_H=\frac{Q}{r_+}.
\end{equation}

\subsection{Equations of motion and dictionary}

We now consider a charged, massive scalar in the background of this RN BH. The action for the scalar takes the form
\begin{equation}
    S=\int d^4x\sqrt{-g}\left(-g^{\mu\nu}(\nabla_\mu\varphi)^*\nabla_\nu\varphi-\mu^2\varphi^*\varphi\right),
\end{equation}
where
\begin{equation}
    \nabla_\mu=D_\mu+ieA_\mu,
\end{equation}
and $D_\mu$ is the Levi-Civita connection. The gauge potential is precisely the one given in eq. \eqref{eq:gaugepotentialRN}. Let us now obtain the equations of motion. By varying the action with respect to $\varphi^*$ we obtain
\begin{equation}
    (\nabla^2-\mu^2)\varphi=0.
\end{equation}

The full Laplacian, including the gauge connection, can be expanded as 
\begin{equation}
    \nabla^2\varphi=D^2\varphi+2ieA^\mu\partial_\mu\varphi-e^2A^2\varphi+ie\varphi D^\mu A_\mu,
\end{equation}
where $D^2$ is the Laplacian of the Levi-Civita connection. Plugging in the form of $A_\mu$ in the black hole background, and expanding the field in Fourier modes in time (this is possible because the background is stationary) and in spherical harmonics in the angular variables (due to the spherical symmetry of the background)
\begin{equation}
    \varphi(t,r,\theta,\phi)=\int \frac{d\omega}{2\pi}\sum_{l,m}e^{-i\omega t}Y_{l,m}(\theta,\phi)R(r)_{\lambda\omega},\label{eq:fieldFouriermodes}
\end{equation}
the equation of motion reduces to \cite{Huang_2016}

\begin{equation}
    \left[\frac{1}{r^2}\partial_r (\Delta_{\rm{RN}}\partial_r)+\frac{1}{f}\left(\omega-\frac{eQ}{r}\right)^2-\left(\frac{\lambda}{r^2}+\mu^2\right)\right]R(r)_{\lambda\omega}=0,
\end{equation}
where
\begin{equation}
    \lambda=l(l+1)
\end{equation}
is the angular eigenvalue associated with the spherical harmonic $Y_{l,m}$. From now on, we omit the subscripts of the radial function to ease the notation.  Defining $\psi=\Delta_{\rm{RN}}^{\frac{1}{2}}R$ and $z=\frac{r-r_-}{r_+-r_-}$, the previous equation becomes
\begin{equation}
    \partial_z^2\psi+V\psi=0.
    \label{eq:radialdiffeqRN}
\end{equation}

The potential has the form
\begin{equation}
    V=\frac{1}{z^2(1-z)^2}\sum_{i=0}^4V_iz^i.
\end{equation}

The explicit formulas for $V_i$ can be found in appendix \ref{appendix:potentialRN}. Comparing this last equation with the confluent Heun equation written in normal form \cref{eq:confluentHeunCFTparam}, we obtain the dictionary\footnote{Note that \cref{eq:confluentHeunCFTparam} is invariant independently under $a_0\to-a_0$, $a_1\to-a_1$ and $(m_3,L)\to(-m_3,-L)$. Therefore, the dictionary is not unique, but there are $2^3$ equivalent choices.}
\begin{equation}
\begin{aligned}
    L=&-2i\delta rk;\\
    m_3=&\, i\frac{M(2\omega^2-\mu^2)-\omega eQ}{k};\\
    a_0=&\,ir_-\frac{eQ-r_-\omega}{\delta r};\\
    a_1=&\,ir_+\frac{eQ-r_+\omega}{\delta r};\\
    u=&\,e^2Q^2-r_+^2\mu^2+\omega^2\left(3r_+^2+2r_+r_-+r_-^2\right)-2eQ\omega\left(2r_++r_-\right)-\lambda.
    \label{eq:dictionaryRN}
\end{aligned}
\end{equation}

When writing these expressions, we have defined $\delta r\coloneqq r_+-r_-$ and $k\coloneqq\sqrt{\omega^2-\mu^2}$. We also define for later convenience the effective frequency
\begin{equation}
    \omega_\mathrm{eff}\coloneqq \omega-\frac{eQ}{r_+}.
\end{equation}

\subsection{Classical exact greybody factor}\label{sec:RNclassicalgreybodyfactor}

With the setup explained in the previous subsection, we proceed to obtain the exact classical greybody factor. It is computed as the ratio of the absorbed flux at the horizon to the incident flux at infinity. To compute it, we will make use of the conserved probability flux $\Phi=\mathrm{Im}\left(\psi^\dagger\partial_z\psi\right)$ associated with the Schrödinger-type equation \eqref{eq:radialdiffeqRN}. In terms of the original function $R(r)$ the conserved flux is $\mathcal{W}=\Delta_{\rm{RN}}\,\mathrm{Im}\left(R^\dagger\partial_rR\right)$, which coincides with $\Phi$ up to a constant factor. We will now compute the flux absorbed at the horizon and incoming at infinity. An incoming wave at the horizon behaves as
\begin{equation}
    R\sim(r-r_+)^{-i\frac{\omega_{\rm{eff}}}{4\pi T_H}}.
\end{equation}

Considering the expression for $a_1$ in the dictionary, this is equivalent to imposing that our solution around $z=1$ is
\begin{equation}
    \psi(z)=\psi^{(1)}_+=(z-1)^{\frac{1}{2}+a_1}\left(1+\mathcal{O}(z-1)\right).
\end{equation}

Therefore, the absorbed flux at the horizon is
\begin{equation}
    \Phi_\mathrm{abs}=\mathrm{Im}\,a_1.
\end{equation}

To compute the incoming flux at infinity we have to make use of the connection coefficients \cref{eq:connectionconfluentHeun}, from which we see that the solution expanded at infinity is
\begin{equation}
    \psi(z)=C_{++}e^{Lz/2}z^{-m_3}\left(1+\mathcal{O}(z^{-1})\right)+C_{+-}e^{-Lz/2}z^{m_3}\left(1+\mathcal{O}(z^{-1})\right).
\end{equation}

Given the expression for $L$ in terms of the gravitational parameters, we see that the incoming wave corresponds to the exponential $e^{Lz/2}$. So, the incoming flux from infinity is
\begin{equation}
    \Phi_{\mathrm{in}}=\frac{\mathrm{Im}L}{2}\vert C_{++}\vert^2.
\end{equation}

The greybody factor is then the ratio of these two fluxes:
\begin{equation}
    P_c=\frac{\Phi_{\mathrm{abs}}}{\Phi_{\mathrm{in}}}=\frac{2\mathrm{Im}a_1}{\mathrm{Im}L\vert C_{++}\vert^2}.\label{eq:FullGreybodyfactorRN}
\end{equation}

Noticing that $\mathrm{Im}L=-\abs{L}$ and writing explicitly the connection coefficient $C_{++}$, we obtain
\begin{equation}
    P_c=\frac{-2\mathrm{Im}\,a_1}{\Big\vert\sum_{\sigma=\pm}\frac{\Gamma(1+2a_1)\Gamma(1-2\sigma a)\Gamma(-2\sigma a)L^{-m_3+\sigma a}e^{\frac{1}{2}(-\sigma\partial_a+\partial_{a_1}-\partial_{m_3})F}}{\Gamma(\frac{1}{2}+ a_1+a_0-\sigma a)\Gamma(\frac{1}{2}+ a_1-a_0-\sigma a)\Gamma(\frac{1}{2}-m_3-\sigma a)}\Big\vert^{2}}.
    \label{eq:GreybodyfactorRN}
\end{equation}

Let us now work out the leading contribution to this greybody factor in the near-extremal limit. To do so, we first need to consider the explicit expression for $a$, which at zero-instanton order is given by
\begin{equation}
    a=\sqrt{\frac{1}{4}+\ell(\ell+1)-e^2Q^2+\mu^2r_+^2+2eQ\omega(2M+r_+)-\omega^2(4M^2+2r_+^2)}+\mathcal{O}(L).
    \label{eq:a0instanton}
\end{equation}

We remark that $a$ remains real and positive in the range of parameters we work with. The computation of $a$ and its reality is discussed at greater length in subsection~\ref{sec:IntermediateRegion} and appendix~\ref{app:period_resummation}. Under this assumption that $a>0$, the channel proportional to $L^{-a}$ will dominate the sum and the truncation of the connection coefficient must be consistently carried out as discussed in appendix~\ref{appendix:CancellationPoles}. Therefore, to extract the leading zero-instanton we must keep the leading channel, while truncating to zero instantons the quantities $F$ and $a$. Concretely, this means setting $F=0$ and $a=a^{(0)}=\sqrt{\frac14-u}$, and keeping only the leading channel:\footnote{To quantify the effect of neglecting the instanton corrections, we express $C_{++}=C_{++}^{(0)}+\Delta C_{++}$, where $C_{++}^{(0)}$ is the zero instanton contribution and $\Delta C_{++}$ includes all the instanton corrections. Substituting the dictionary, this yields
\begin{equation*}
    \frac{\Delta C_{++}}{C_{++}^{(0)}}=Q^2(\omega-e)k+\mathcal{O}\qty(\delta r e,\delta r \omega,Q^3\omega^3,Q^3e^3).
\end{equation*}
}
\begin{equation}
    P_c\approx-2\mathrm{Im}a_1\Bigg\vert\frac{\Gamma(\frac{1}{2}+ a_1+a_0+a)\Gamma(\frac{1}{2}+ a_1-a_0+a)\Gamma(\frac{1}{2}-m_3+a)}{\Gamma(1+2a_1)\Gamma(1+2a)\Gamma(2a)}L^{m_3+ a}\Bigg\vert^{2}.    
    \label{eq:LeadingGreybodyfactorRN}
\end{equation}

Partially substituting the dictionary \eqref{eq:dictionaryRN}, this is written more explicitly as
\begin{equation}
    \omega_\mathrm{eff}\qty(4kr_+^2)^{2a}\qty(2\pi T_H)^{2a-1}e^{\pi\Im (m_3)}\abs{\frac{\Gamma(\frac{1}{2}+ a_1+a_0+a)\Gamma(\frac{1}{2}+ a_1-a_0+a)\Gamma(\frac{1}{2}-m_3+a)}{\Gamma(1+2a_1)\Gamma(1+2a)\Gamma(2a)}}^2.
    \label{eq:HypergeometricGreybodyfactor}
\end{equation}

If we furthermore keep only the zero-instanton expression for $a$ and we approximate all the parameters that appear as arguments in our $\Gamma$-functions to leading order in the temperature, or equivalently in $\delta r$, we see that our expression precisely reduces to eq. (2.62) in \cite{rakic2025evaporationnearextremalblackholes}. 

Having extracted the leading contribution, we now examine the
effects of the higher-order terms. In particular, we focus on the corrections
to the $a$-period, which modify the radial scaling of the solutions
and admit an interpretation in terms of classical RG running.

\subsection{Logarithmic scaling of the classical amplitude and effective angular momentum}\label{sec:classicalRG}

The period $a$ appearing in the full Heun solutions resums the logarithms that arise when considering propagation through the BH geometry. For Kerr black holes, its relation to the so-called renormalised angular momentum has been established
in \cite{Bautista:2023sdf}, while the connection between this quantity
and classical RG evolution has been developed in
\cite{Ivanov:2024sds}. To study this effect in our RN setup, we focus on the intermediate region described in appendix~\ref{appendix:Heun_equation}, which is defined by $1\ll z\ll \abs{L^{-1}}$. We recall the expansion of the solutions in this region
\begin{equation}
    \psi^{(\mathrm{int})}_\theta=\qty(\frac{1}{z})^{-\frac12+\theta a}(1+\mathcal{O}(z^{-1},Lz)).
\end{equation}

Expanding the leading behaviour of these solutions we find
\begin{equation}
\psi_\theta^{(\mathrm{int})}
=z^{\frac12-\theta a^{(0)}}
\left(1-\theta\delta a\log z+\cdots\right),
\qquad\delta a=\frac{Lm_3(u+a_0^2-a_1^2)}
{4u\,a^{(0)}}.
\end{equation}

$\delta a$ is the order $L$ correction to the $a$-period: $a=a^{(0)}+\delta a+\mathcal{O}(L^2)$ (see eq.~\ref{eq:a_series}). To exhibit the RG interpretation, we introduce an arbitrary dimensionless
matching point $z_m$ and write
\begin{equation}
\psi_\pm
=A_\pm(z_m)\,z^{\frac12\pm a^{(0)}}
\left(
1\pm\delta a\log\frac{z}{z_m}
+\ldots
\right).
\end{equation}

Here $A_\pm(z_m)$ are the renormalised amplitudes of the two branches for a fixed solution. Independence of that solution
from $z_m$ implies
\begin{equation}
\frac{d\log A_\pm}{d\log z_m}
=\pm\delta a+\mathcal{O}(L^2).\label{eq:amplitudeindependence}
\end{equation}

Thus, the first Heun exponent correction is identified with
the logarithmic classical evolution of the amplitudes. This structure parallels the classical RG evolution of multipoles
in gravitational EFT
\cite{Ivanov:2025ozg}.
For Kerr, the Heun characteristic exponent is related to the
frequency-dependent renormalised angular momentum
\cite{Bautista:2023sdf}. Analogously, we interpret
\begin{equation}
    l_{\mathrm{renorm}}(\omega)=a(\omega)-\frac12
\end{equation}
as the effective radial angular-momentum parameter in the RN problem.

\section{Quantum corrections from Schwarzian quantum mechanics}\label{sec:SchwarzianFull}
Near-extremal BHs suffer strong quantum effects, particularly in the near-horizon region~\cite{brown2024evaporationchargedblackholes}. For the RN BH, the near-horizon region becomes an approximately $\mathrm{AdS}_2\times S^2$ geometry. We can see this by introducing the coordinate 
\begin{equation}
    \rho=\frac{r-r_+}{r_+^2}=(z-1)\frac{\delta r}{r_+^2},
\end{equation}
and focusing in the near-horizon region at first non-trivial order in the temperature the metric takes the form of an $\mathrm{AdS}_2$ BH times $S^2$:
\begin{equation}
    ds^2\simeq r_+^2\qty(-\rho(\rho+4\pi T_H)dt^2+\frac{d\rho^2}{\rho(\rho+4\pi T_H)})+r_+^2(d\theta^2+\sin^2\theta d\phi^2),\label{eq:AdS2metric}
\end{equation}
while keeping the original time and temperature conventions unchanged. At leading order in the temperature, the gravitational dynamics of the
$\mathrm{AdS}_2$ throat are described by the Schwarzian theory living on its boundary \cite{maldacena2016conformalsymmetrybreakingdimensional,Iliesiu_2021}. Its Euclidean action is
\begin{equation}
    S_{\mathrm{Sch}}[h]
    =-C\int_0^\beta du\,
    \left\{
        \tan\left(\frac{\pi h(u)}{\beta}\right),u
    \right\},
    \qquad
    C=Q^3=E_b^{-1},
    \qquad
    \beta=T_H^{-1},
    \label{eq:SchwarzianActionRN}
\end{equation}
where
\begin{equation}
    \{X,u\}
    =\frac{X'''}{X'}
    -\frac32\left(\frac{X''}{X'}\right)^2
\end{equation}
is the Schwarzian derivative with $'$ denoting derivatives with respect to $u$. Here, $h(u)$ denotes the thermal
boundary reparametrization. 
According to the alanysis in \cite{Betzios:2025sct}, the effect of 
the soft Maxwell modes in this regime are negligible.

We now couple the scalar perturbation to this theory by dimensionally reducing the field on the $S^2$ factor
\begin{equation}
    \varphi(t,r,\Omega)=\sum_{l,m}\phi_{lm}(t,r)Y_{lm}(\Omega),
\end{equation}
and treating each of the coefficients of the normalized spherical harmonics $\phi_{lm}$ as fields propagating in $\mathrm{AdS}_2$. The reduction of the original 4d action for each of the fields gives

\begin{equation}
    S_{lm}=-\int d^2x\sqrt{-g_2}\qty[r^2\bigl(\nabla^{(2)}\phi_{lm}\bigr)^*\nabla^{(2)}\phi_{lm}+\qty(r^2\mu^2+l(l+1))\abs{\phi_{lm}}^2].
\end{equation}

Here $\nabla^{(2)}$ denotes the two-dimensional gauge-covariant
derivative,
\begin{equation}
    \nabla^{(2)}\phi_{lm}
    =\left(D^{(2)}+ieA\right)\phi_{lm},
\end{equation}
where $D^{(2)}$ is the Levi-Civita derivative associated with
$g_2$. Since $\phi_{lm}$ is a scalar,
$D_a^{(2)}\phi_{lm}=\partial_a\phi_{lm}$. At leading order in the near-horizon expansion, the term $r^2$ in the kinetic term is replaced by $r_+^2$. Therefore, the canonically normalized field is
\begin{equation}
    \chi_{lm}=r_+\phi_{lm}.
\end{equation}

The coupling is then modelled by treating each of the fields $\chi_{lm}$ as a source for an operator that perturbs the Schwarzian quantum mechanics. The response to the scalar
perturbation is described through the matrix elements of this operator, from which one can compute the greybody factor. Before computing the transition rates, we first
study the operator's transformation under boundary
reparametrizations and then determine its effective scaling
dimension by matching to the radial solutions.

\subsection{Boundary reparametrizations and effective scaling weights}\label{sec:SchwarzianRG}

In this subsection, we derive the transformations that the operators perturbing the Schwarzian theory undergo under reparametrizations of the $\mathrm{AdS}_2$ boundary due to the coupling to gravity. In particular, we consider the interaction action
\begin{equation}
    S_{\rm{int}}=\int\frac{d\omega}{2\pi}J(-\omega)g(\omega,\Lambda)\mathcal{O}(\omega,\Lambda),\label{eq:intactionRG}
\end{equation}

where $J$ denotes the source, $g$ the coupling and the $\mathcal{O}$ an operator of dimension $\Delta_0$. $\Lambda$ is the renormalisation scale associated
with the radial cut-off near the $\mathrm{AdS}_2$ boundary that we will define more precisely in a moment.
The coupling and operator depend on this scale, while their
product, and hence the interaction action, is independent of
the arbitrary choice of $\Lambda$. The precise identification of these objects will be given in subsection~\ref{sec:Schwarzian_matching} after we match the Schwarzian computation with the full semiclassical result. We now focus on obtaining the form of the transformation of the operator under reparametrizations of the boundary.

First of all, we need to study how the reparametrizations affect scales in this setup. Introducing a new coordinate $y=\frac{1}{\rho}$, we write the $\mathrm{AdS}_2$ metric given in~\cref{eq:AdS2metric} close to the boundary $y\to0$ as
\begin{equation}
    ds^2=\frac{r_+^2}{y^2}\qty(-dt^2H(y)+\frac{dy^2}{H(y)}),
\end{equation}
where
\begin{equation}
    H(y)=1+4\pi T_Hy.
\end{equation}

The induced metric on the boundary is then $g_{tt}=-\frac{r_+^2}{y_0^2}H(y_0)$, where $y_0$ is a small cut-off that introduces a scale 
\begin{equation}
    \Lambda_0= \frac{\sqrt{H(y_0)}}{y_0}=\sqrt{\rho_0(\rho_0+4\pi T_H)}.
\end{equation}

If we now consider a reparametrization of the boundary $t=h(u)$, we also have to parametrize $y_{\rm{cut}}=y_0g(u)$. Note that we included an explicit power of the small cut-off $y_0$ and the function $g(u)=\mathcal{O}(1)$. With this setup, the induced metric is
\begin{equation}
    ds^2=\frac{r_+^2}{y_0^2g(u)^2}\qty(-h'(u)^2H(y_0g(u))+\frac{y_0^2g'(u)^2}{H(y_0g(u))})du^2.
\end{equation}

Imposing that this is equal to the original induced metric $g_{tt}=-\frac{r_+^2}{y_0^2}H(y_0)$ implies
\begin{equation}
    h'(u)^2H(y_0g(u))=g(u)^2H(y_0)+\frac{y_0^2g'(u)^2}{H(y_0g(u))}.\label{eq:invarianceinducedmetric}
\end{equation}

Solving this perturbatively in $y_0$ gives
\begin{equation}
    g(u)=h'(u)+2\pi T_Hy_0h'(u)(h'(u)-1)+\mathcal{O}(y_0^2).
\end{equation}

Given the reparametrization $t=h(u)$, the temperature also becomes a locally varying quantity
\begin{equation}
    T_{\rm{loc}}(u)=T_Hh'(u).
\end{equation}

Thus, the temperature fluctuations remain small if we consider the boundary fluctuations to be given by $h(u)=u+\eta(u)$ where $\eta$ is small  such that
\begin{equation}
    \frac{\delta T(u)}{T_H}=\eta'(u)\ll1.
\end{equation}

Therefore, from now on we will work at linear order in $\eta$. As a consequence of this $u$-dependence of the cut-off, also the induced scale becomes $u$-dependent:
\begin{equation}
    \Lambda_{\rm{loc}}(u)^2=\frac{H(y_{\rm{cut}})}{y_{\rm{cut}}^2}=\frac{\Lambda_0^2}{h'(u)^2}+\frac{g'(u)^2}{H(y_0g(u))g(u)^2h'(u)^2}.
\end{equation}

This last equation follows directly from \cref{eq:invarianceinducedmetric} before any expansion in the cut-off $y_0$. Noticing that $g'=\mathcal{O}(\eta)$, this implies that
\begin{equation}
    \Lambda_{\rm{loc}}(u)=\Lambda_0(1-\eta'(u))+\mathcal{O}(\eta^2).
\end{equation}

We now proceed to study the transformation of the operator under the reparametrizations $t=h(u)$:
\begin{equation}
    \mathcal{O}^h\qty(u,\Lambda_0)=\qty[h'(u)]^{\Delta_0}\mathcal{O}\qty(h(u),\Lambda_{\rm{loc}}(u)).
\end{equation}

Expanding it for small fluctuations $h(u)=u+\eta(u)$ we find
\begin{equation}
\begin{aligned}
    \mathcal{O}^h\qty(u,\Lambda_0)=\mathcal{O}(u,\Lambda_0)+\eta\partial_u\mathcal{O}(u,\Lambda_0)&+\eta' \Delta_0\mathcal{O}(u,\Lambda_0)\\&+\partial_\Lambda\mathcal{O}(u,\Lambda)\big\vert_{\Lambda=\Lambda_0}(-\eta'\Lambda_0)+\mathcal{O}(\eta^2).
\end{aligned}
\end{equation}

Defining the anomalous dimension as the operator $\hat{\gamma}$ such that
\begin{equation}
    \Lambda\partial_\Lambda\mathcal{O}(t,\Lambda)=-\hat{\gamma}(i\partial_t,\Lambda)\mathcal{O}(t,\Lambda),
\end{equation}
the infinitesimal transformation of the operator can be written as
\begin{equation}
    \delta_\eta\mathcal{O}(u,\Lambda_0)=\eta\partial_u\mathcal{O}(u,\Lambda_0)+\eta'(\Delta_0+\hat\gamma(i\partial_u,\Lambda_0))\mathcal{O}(u,\Lambda_0).\label{eq:PrimaryTransformation_timeindependent}
\end{equation}

We can understand the full transformation as a canonical transformation of the primary of dimension $\Delta_0$ that we started with
\begin{equation}
    \delta_{\rm{can}}\mathcal{O}=\eta\partial_u\mathcal{O}+\eta'\Delta_0\mathcal{O},
\end{equation}
plus an extra transformation due to the anomalous dimension of the operator and the local fluctuations of the scale
\begin{equation}
    \delta_{\rm{loc}}\mathcal{O}=\eta'\hat\gamma\mathcal{O}.
\end{equation}

Considering a
boundary fluctuation of frequency $q$,
\begin{equation}
    \eta(u)=e^{-iuq}\eta_q,
\end{equation}
\cref{eq:PrimaryTransformation_timeindependent} implies the following transformation for the Fourier modes of the operator
\begin{equation}
    \delta_\eta\mathcal{O}(\omega+q,\Lambda_0)=-i\eta_q\Big[\omega+q\qty(\Delta_0+\gamma(\omega,\Lambda_0))\Big]\mathcal{O}(\omega,\Lambda_0).
\end{equation}

Inspecting the term proportional to $q$ in this last formula, we read off the effective scaling dimension
$\Delta(\omega)=\Delta_0+\gamma(\omega,\Lambda_0)$. As we will see next, considering the full radial solutions we encountered when studying the classical scattering does indeed predict frequency dependent scaling dimension\footnote{To fully support this result a complete analysis of the renormalised Wilsonian effective action for the Schwarzian modes could be drawn but this goes beyond the scope of this paper.}.

\subsection{Improved scaling dimension}\label{sec:IntermediateRegion}

We now compare the behaviour of the radial solutions with the generic behaviour of fields near the boundary of $\rm{AdS}_2$ to extract the scaling dimension of the operators. For each field $\chi_{lm}$, given the usual $\mathrm{AdS}/\mathrm{CFT}$ correspondence, we can read the scaling dimension of its dual operator from the asymptotic behaviour of the field itself close to the $\mathrm{AdS}_2$ boundary. The general solution of the wave equation in $\mathrm{AdS}_2$ behaves asymptotically as
\begin{equation}
    \chi_{lm}\sim \chi_\mathrm{sc}\rho^{\Delta-1}+\chi_\mathrm{res}\rho^{-\Delta}.\label{eq:expansion_AdS2_asymptotics}
\end{equation}

To determine the scaling dimension of the operator, we notice that the $\mathrm{AdS}_2$ boundary corresponds to the intermediate region described in appendix~\ref{appendix:Heun_equation}, which is defined by $1\ll z\ll \abs{L^{-1}}$. We recall the expansion of the radial solutions in this region
\begin{equation}
    \psi^{(\mathrm{int})}_\theta=\qty(\frac{1}{z})^{-\frac12+\theta a}(1+\mathcal{O}(z^{-1},Lz)).
\end{equation}

Considering an ingoing solution at the horizon and taking into account the rescalings from the normal-form solutions $\psi$ to $\chi_{lm}$ together with the fact that $\Delta_{\rm{RN}}=\delta r^2z(z-1)\sim\delta r^2z^2$ for large $z$, the canonically normalized throat field $\chi_{lm}$ has an expansion in the intermediate region of the form
\begin{equation}
    \chi_{lm}\sim\frac{r_+}{\delta r}\qty(\tilde C_{++}z^{-\frac12-a}+\tilde C_{+-}z^{-\frac12+a}).\label{eq:behaviour_intregion}
\end{equation}

Comparing these two expansions close to the $\mathrm{AdS}_2$ boundary, we identify the scaling dimension of the perturbing operator to be

\begin{equation}
    \Delta=\frac{1}{2}+a.\label{eq:ScalingDimension}
\end{equation}

We use the near-zone approximation to evaluate the Schwarzian response, while matching it to the full radial problem. This matching retains far-zone information in both the effective conformal dimension \(\Delta_{\mathrm{eff}}(\omega)=\tfrac12+a(\omega)\) and a frequency-dependent coupling, specified in \ref{sec:Schwarzian_matching}. Our working ansatz is that, mode by mode, the matched operator has the standard Schwarzian matrix elements with \(\Delta\) replaced by \(\Delta_{\mathrm{eff}}(\omega)\). Radial matching motivates this prescription; a derivation of the dressed operator and its correlator from the Wilsonian boundary action is beyond the scope of this work. The quantum rates below are conditional on this ansatz. As we will see in the plots, see figure~\ref{fig:base_superradiance} as an example, these corrections do not significantly affect the result in the regime in which the quantum corrections are relevant, thus, confirming the applicability of the hypergeometric approximation in this regime.

We remark that the scaling dimension that we find is  the renormalised angular momentum of the perturbation (plus one) that we discussed in subsection~\ref{sec:classicalRG}. Also, as expected from the discussion in subsection~\ref{sec:SchwarzianRG}, this effective scaling dimension depends on the frequency $\omega$. To fully make sense of this identification of the scaling dimension, we cannot trust the expression of $a$ given as a series in $L$. In particular, close to the values of $u=\frac14-\frac{n^2}4$, with $n\in\mathbb Z^+$, the series expansion blows up. Instead, to fully determine the scaling dimension we make use of the resummed version of $a$ obtained in appendix~\ref{app:period_resummation}, where we show that the resummed expression agrees excellently with the numerically computed values.

Looking at the series expansion of $a$ in terms of $u$ given in \cref{eq:a_series}, one obtains the naive bound $\frac14-u\geq0$ for the scaling dimension to remain real. As a check, we see that this condition evaluated at $\omega=0$,
\begin{equation}
    \qty(l+\frac12)^2+r_+^2\mu^2-e^2Q^2\geq0,\label{eq:BFboundRB}
\end{equation}
is compatible with the BF bound found in \cite{Chen_2017} once we specify to the RN case their result in eq. (17). In a slightly different setup, a similar BF bound was found for a particle in $\mathrm{AdS}_2$ in presence of a constant electric field~\cite{Pioline:2005pf}. In both of these cases, the interpretation was that above the bound, Schwinger pair production becomes relevant and should be taken into account to properly describe the physics. In our setup, this condition gives an upper bound for the allowed frequencies once the mass and charge of the perturbation have been fixed:
\begin{align}
\omega_{\rm{max}} &=
\frac{eQ(3M+\sqrt{M^2-Q^2})}
{4M^2+2r_+^2}
\nonumber\\
&+
\frac{
\sqrt{
e^2Q^2(3M+\sqrt{M^2-Q^2})^2
+(4M^2+2r_+^2)
\left[
\left(l+\frac12\right)^2-e^2Q^2+\mu^2r_+^2
\right]
}
}{
4M^2+2r_+^2
}.\label{eq:omegamax}
\end{align}

However, the series expansion for $a$ is not reliable in all the frequency range. Therefore, one should use the resummed version obtained in \cref{eq:cosine_period_invariant}, with the inconvenience that finding an analytical expression for this improved bound is not possible. In all of the cases we have checked, the bound obtained from the resummed expression for $a$ turns out to be at a slightly higher frequency than the one obtained from the naive $\frac14-u\geq0$. Consequently, all the plots we show will be cut off at a frequency slightly lower than the predicted bound.

\subsection{Coupling to the Schwarzian theory and transition rates}\label{sec:Schwarzian}

Having identified the effective scaling dimension, we now proceed to compute the response of the Schwarzian sector to the scalar perturbation. The response is encoded in the emission and absorption rates, from which the quantum-corrected greybody factor can then be computed~\cite{Iliesiu_2021,Emparan:2025qqf,Betzios:2025sct}. Denoting the Fourier coefficients of the boundary source
$\chi_{\mathrm{sc}}$ by $B_\omega$, the interaction action takes the form
\begin{equation}
    S_{\mathrm{int}}
    =\int\frac{d\omega}{2\pi}\,
    B_\omega\mathcal O_\Delta(-\omega)+\mathrm{h.c.}\label{eq:interaction_action}
\end{equation}

Comparing again the two expansions \cref{eq:expansion_AdS2_asymptotics} and \cref{eq:behaviour_intregion} after writing the coordinate $z$ in terms of $\rho$, fixes the normalization of the Fourier coefficient to be 
\begin{equation}
    B_\omega=r_+^{2\Delta-1}\delta r^{-\Delta}\widetilde{C}_{+-}.
\end{equation}

To derive the exact expression of the interaction action in terms of the data at asymptotic infinity, we also need to properly normalize the modes incoming from infinity. In particular, an incoming mode of amplitude $A_\omega$ behaves as follows at asymptotic infinity~\cite{BreenMontagnonTaylorWinstanley2026Modes}
\begin{equation}
    R_{\rm{in}}\sim\frac{A_\omega}{\sqrt{4\pi k}}r^{-1-m_3}e^{-ikr}.
\end{equation}

Given that we take our solution to be a purely incoming wave at the horizon $\psi=\psi^{(1)}_+$, it can be expanded at infinity as $\psi\sim C_{++}e^{Lz/2}z^{-m_3}+C_{+-}e^{-Lz/2}z^{m_3}$. From this behaviour, considering the rescaling from $\psi$ to $R$, we read off
\begin{equation}
    \abs{A_\omega}^2=4\pi k\abs{C_{++}}^2.
\end{equation}

Finally, the source amplitude per normalized incoming mode (squared) is
\begin{equation}
    \abs{\mathcal{G}_\omega}^2\coloneqq\abs{\frac{B_\omega}{A_\omega}}^2=\frac{r_+^{4\Delta-2}}{4\pi k\delta r^{2\Delta}}\abs{\frac{\tilde C_{+-}}{C_{++}}}^2.\label{eq:couplingHamiltonian}
\end{equation}

Consequently, the quantized boundary source has the incoming-mode expansion for the annihilation part
\begin{equation}
    \widehat{\chi}_{\mathrm{sc,in}}(t)
    =
    \int d\omega\,
    \mathcal G_\omega a_{\omega lm}e^{-i\omega t}.
\end{equation}

Its Hermitian conjugate containing the operators $a_{\omega lm}^\dagger$ supplies the particle-creation term in the
interaction. Here, $a_{\omega lm}$ and $a_{\omega lm}^\dagger$ are the normalized creation and annihilation operators of the modes incoming from asymptotic infinity:
\begin{equation}
    [a_{\omega lm},a^\dagger_{\omega'l'm'}]
    =
    \delta(\omega-\omega')\delta_{ll'}\delta_{mm'}.
\end{equation}

At fixed background and
perturbation parameters, we compute the absorption and emission
rates using Fermi's golden rule. In order to carry out these computations, we will need the following quantities \cite{Yang_2019,brown2024evaporationchargedblackholes}. The density of states is given by the expression
\begin{equation}
    \rho(E_f)=\frac{e^{S_0}}{2\pi^2E_{b}}\sinh\left(2\pi\sqrt{2\frac{E_f}{E_b}}\right)\Theta(E_f),\label{eq:SchwarzianDensityStates}
\end{equation}

and the matrix elements with an insertion of the operator $\mathcal{O}_\Delta$ are
\begin{equation}
    \abs{\bra{E_f}\mathcal{O}_\Delta\ket{E_i}}^2=N_\Delta^2\frac{2e^{-S_0}}{(2E_b^{-1})^{2\Delta}\Gamma(2\Delta)}\Gamma^\Delta_{E_f,E_i}.\label{eq:SchwarzianMatrixelements}
\end{equation}

In these formulae, we have introduced the semiclassical entropy of the extremal BH $S_0$, the energy above extremality available to the BH $E_i=M-Q$, the breakdown scale $E_b=Q^{-3}$,  and the notation
\begin{equation}
    \Gamma^\Delta_{E_f,E_i}=\Gamma\left(\Delta\pm i\sqrt{2E_fE_b^{-1}}\pm i\sqrt{2E_iE_b^{-1}}\right).\label{eq:SchwarzianGammaproducts}
\end{equation}

The effective operator $\mathcal{O}_\Delta$ depends on the background and perturbation
parameters. We therefore allow its normalization to have an analogous dependence. At fixed values of these parameters, we write
\begin{equation}
    \mathcal O_\Delta
    =
    N_\Delta\,
    \widehat{\mathcal O}_{\Delta}.
\end{equation}

Here $\widehat{\mathcal O}_\Delta$ has the standard Schwarzian
matrix elements given by the product of $\Gamma$-functions. This normalization does not modify the density
of states or the normalization of the energy eigenstates and it will be fixed by demanding that the computation of the greybody factor using the Schwarzian theory reduces to the semiclassical result given by \cref{eq:FullGreybodyfactorRN}. Lastly, we focus on the $l=0$ sector, so that the angular momentum of the BH remains zero. Therefore, we take the final energies to be $E_f=E_i\pm\omega_{\rm{eff}}$, where the energy carried by the probe is $\omega_{\rm{eff}}=\omega-e\Phi_H$.\footnote{Near extremality, $1-\Phi_H=2\pi QT_H+\mathcal O((QT_H)^2)$.
Exact conservation gives
$E_f=E_i\pm\omega_{\mathrm{eff}}\mp e(1-\Phi_H)$. We neglect the last term in a joint near-extremal and weak-charge
probe approximation.} We use this horizon frequency as the energy transferred after emission/absorption.

Having fixed all the quantities we need, let us proceed to compute the transition rates from which we will obtain the greybody factor. After quantization, the total Hilbert space of the BH/scalar field system will be $\mathcal{H}=\mathcal{H}_{\rm{BH}}\otimes\mathcal{H}_{\rm{pert}}$. Given the interaction term in the action \cref{eq:interaction_action}, an excitation of the field $\chi_{\rm{sc}}$ will drive some transition in the BH Hilbert space:

\begin{equation}
\ket{E_i,Q_i}\otimes\ket{N_i}\rightarrow\ket{E_i\pm\omega_\mathrm{eff},Q_i\pm e}\otimes\ket{N_i\mp 1}.
\end{equation}

The absorption and emission rates, associated with the $+$ and $-$ signs in the previous formula respectively, can be computed by Fermi's Golden rule in the leading order approximation in perturbation theory:
\begin{align}
    \Gamma_{\rm{abs}}&=2\pi\abs{\mathcal{G}_\omega}^2\rho(E_i+\omega_{\rm{eff}})\abs{\bra{E_i+\omega_{\rm{eff}},Q_i+e}\mathcal{O}_\Delta\ket{E_i,Q_i}}^2\abs{\bra{N_i-1}a_{\omega lm}\ket{N_i}}^2\\
    \Gamma_{\rm{emit}}&=2\pi\abs{\mathcal{G}_\omega}^2\rho(E_i-\omega_{\rm{eff}})\abs{\bra{E_i-\omega_{\rm{eff}},Q_i-e}\mathcal{O}_\Delta^\dagger\ket{E_i,Q_i}}^2\abs{\bra{N_i+1}a_{\omega lm}^\dagger\ket{N_i}}^2.
\end{align}

The occupation-number matrix elements are
$\abs{\bra{N_i-1}a_{\omega lm}\ket{N_i}}^2=N_i$
and\\
$\abs{\bra{N_i+1}a_{\omega lm}^\dagger\ket{N_i}}^2=N_i+1$. Working in the limit in which the occupation number of the perturbation is very big, $N_i\gg1$, both can be approximated by $N_i$. With our continuum mode normalization, the incident number flux per unit
frequency is $N_i/(2\pi)$. Therefore, the greybody factor can be computed from these rates by the formula 
\begin{equation}
    P_q(\omega)=\frac{2\pi}{N_i}\left(\Gamma_\mathrm{abs}(\omega)-\Gamma_\mathrm{emit}(\omega)\right). \label{eq:greybodyfactorSchwarzian}
\end{equation}

Note that the expected particle number of the wave, $N_i$, cancels in the large $N_i$ limit once we substitute the absorption and emission rates in eq. \eqref{eq:greybodyfactorSchwarzian}. The remaining undetermined constant $N_\Delta$ will now be determined by imposing that the semiclassical result is recovered in the appropriate limit. 

\subsection{Matching with semiclassics}\label{sec:Schwarzian_matching}
To fix the normalization constant we have introduced, we consider spontaneous emission into an initially unoccupied mode with $N_i=0$. We do so in the semiclassical limit in order to compare the result with the Hawking emission rate. In this setup, we have
\begin{equation}
    \abs{\bra{N_i-1}a_{\omega lm}\ket{N_i}}^2=0,\qquad \abs{\bra{N_i+1}a_{\omega lm}^\dagger\ket{N_i}}^2=1.
\end{equation} 

Let us now study how the factors involving the density of states and the squared matrix element behave in the semiclassical limit, defined by $E_i/E_b\gg1$ and
$|\omega_{\rm eff}|/E_i\ll1$, with $\Delta$ and
$\omega_{\rm eff}/T_H$ held fixed. 
After the normalization is set, we will retain the quantum corrections at finite energies.
We assume that $\Delta$ is real. Let us start with the $\Gamma$-functions.
\begin{equation}
\begin{aligned}
    &\Gamma\qty(\Delta\pm i\qty(\sqrt{2E_iE_b^{-1}}+\sqrt{2(E_i-\omega_\mathrm{eff})E_b^{-1}}))\\&\approx\qty(4\pi T_H E_b^{-1})^{2(\Delta-1)}\Gamma\qty(1\pm i\qty(\sqrt{2E_iE_b^{-1}}+\sqrt{2(E_i-\omega_\mathrm{eff})E_b^{-1}}))  
\end{aligned}
\end{equation}
and
\begin{equation}
\begin{aligned}    
    \Gamma\qty(\Delta\pm i\qty(\sqrt{2E_iE_b^{-1}}-\sqrt{2(E_i-\omega_\mathrm{eff})E_b^{-1}}))\approx\Gamma\qty(\Delta\pm i\frac{\omega_\mathrm{eff}}{\sqrt{2E_iE_b}})\approx\abs{\Gamma\qty(\Delta+2a_1)}^2.
\end{aligned}
\end{equation}

In the process, we have identified $\sqrt{2E_iE_b}=2\pi T_H+\mathcal{O}(T_H^2)$ and noticed that $a_1=-i\frac{\omega_{\rm{eff}}}{4\pi T_H}$. Now, making use of the identity 
\begin{equation}
    \Gamma\qty(1\pm ic_1\pm ic_2)=2\pi^2\frac{c_1^2-c_2^2}{\cosh(2\pi c_1)-\cosh(2\pi c_2)},
\end{equation}
easily derived from Euler's reflection formula for the $\Gamma$-function, we see that
\begin{equation}
\begin{aligned}    
    &\sinh\qty(2\pi \sqrt{2(E_i-\omega_\mathrm{eff})/E_b})\Gamma\qty(1\pm i\qty(\sqrt{2E_iE_b^{-1}}+\sqrt{2(E_i-\omega_\mathrm{eff})E_b^{-1}}))\\=&\frac{4\pi^2\omega_\mathrm{eff}/E_b\sinh\qty(2\pi \sqrt{2(E_i-\omega_\mathrm{eff})/E_b})\Gamma\qty(1\pm i\qty(\sqrt{2E_iE_b^{-1}}-\sqrt{2(E_i-\omega_\mathrm{eff})E_b^{-1}}))^{-1}}{\cosh\qty(2\pi\sqrt{2E_iE_b^{-1}})-\cosh\qty(2\pi\sqrt{2(E_i-\omega_\mathrm{eff})E_b^{-1}})}\\\approx&
    \frac{4\pi^2}{E_b}\frac{\omega_\mathrm{eff}}{e^{\omega_\mathrm{eff}/T_H}-1}\frac{1}{\abs{\Gamma\qty(1+2a_1)}^2}.
\end{aligned}
\end{equation}

Putting all these factors together and writing $\Delta=a+1/2$, we find that

\begin{equation}
\begin{aligned}
    \rho(E_i-\omega_\mathrm{eff})\abs{\bra{E_i-\omega_{\rm{eff}},Q_i-e}\mathcal{O}^\dagger_\Delta\ket{E_i,Q_i}}^2
    \approx&\frac{N_\Delta^2\omega_\mathrm{eff}}{e^{\omega_\mathrm{eff}/T_H}-1}\abs{\frac{\Gamma(\frac{1}{2}+a+2a_1)}{\Gamma(1+2a_1)}}^2\frac{(2\pi T_H)^{2a-1}}{\Gamma(1+2a)}.
\end{aligned}
\end{equation}

Therefore, the semiclassical limit of the spontaneous emission rate is 
\begin{equation}
\begin{aligned}
    \frac{d^2N_\mathrm{q}}{dtd\omega}=&2\pi\abs{\mathcal{G}_\omega}^2\rho(E_i-\omega_{\rm{eff}})\abs{\bra{E_i-\omega_{\rm{eff}},Q_i-e}\mathcal{O}^\dagger_\Delta\ket{E_i,Q_i}}^2\\
    \approx& 2\pi N_\Delta^2\abs{\mathcal{G}_\omega}^2\frac{\omega_\mathrm{eff}}{e^{\omega_\mathrm{eff}/T_H}-1}\abs{\frac{\Gamma(\frac{1}{2}+a+2a_1)}{\Gamma(1+2a_1)}}^2\frac{(2\pi T_H)^{2a-1}}{\Gamma(1+2a)}.\label{eq:SemiclassicalLimitSchwarzianEmissionRate}
\end{aligned}
\end{equation}

By comparing this limit of the quantum corrected emission rate with the semiclassical Hawking emission rate
\begin{equation}
    \frac{d^2N_\mathrm{sc}}{dtd\omega}=\frac{1}{2\pi}\frac{P_c}{e^{\omega_\mathrm{eff}/T_H}-1}=\frac{\omega_\mathrm{eff}}{e^{\omega_\mathrm{eff}/T_H}-1}\frac{1}{8\pi(2\pi T_H)^2 kr_+^2}\frac{1}{\abs{C_{++}}^2},
\end{equation}
we find the combined factor entering the transition rates
\begin{equation}
    N_\Delta^2\abs{\mathcal{G}_\omega}^2=\frac{1}{16\pi^2 k r_+^2(2\pi T_H)^{2a+1}\abs{C_{++}}^2}\Gamma(1+2a)\abs{\frac{\Gamma(1+2a_1)}{\Gamma(\frac{1}{2}+a+2a_1)}}^2.
    \label{eq:HeunnormalizationRN}
\end{equation}

This fixes \(N_\Delta^2|G_\omega|^2\) by matching the Schwarzian emission rate to the full classical Heun greybody factor in the semiclassical overlap \(E_i/E_b\gg1\) and \(|\omega_{\rm eff}|/E_i\ll1\). Applying the resulting normalization at \(E_i\sim E_b\), we assume that, at the order retained here, it acquires no additional energy dependence beyond the matched Heun data, see also \cite{Emparan:2025sao,Emparan:2025qqf,brown2024evaporationchargedblackholes,rakic2025evaporationnearextremalblackholes,Maulik:2025hax,Betzios:2025sct,Luo:2026epp}. Recalling the expression for $\abs{\mathcal{G}_\omega}^2$ given in \cref{eq:couplingHamiltonian}, we can extract the normalization $N_\Delta$ from this last expression:

\begin{equation}
    N_\Delta^2=\frac{2^{2a-1}}{\pi}\Gamma(2a+1)\abs{\frac{\Gamma(1+2a_1)}{\Gamma\qty(\frac12+a+2a_1)}(\Tilde{C}_{+-})^{-1}}^2.
\end{equation}

We can split it as a purely $\mathrm{AdS}_2$ normalization, times a matching factor encoding the data from the full geometry:
\begin{equation}
    N_\Delta^2=N_{\Delta,0}^2\,\abs{\mathcal{Z}_H}^2.
\end{equation}

More concretely, the $\mathrm{AdS}_2$ normalization reads 
\begin{equation}
    N_{\Delta,0}^2=\frac{2^{2\Delta-2}}{\pi}\Gamma(2\Delta)\abs{\frac{\Gamma(\Delta)}{\Gamma(2\Delta-1)}}^2=\frac{2\Delta-1}{\sqrt{\pi}}\frac{\Gamma(\Delta)}{\Gamma\qty(\Delta-\frac12)}.\label{eq:canonical_normalization}
\end{equation}

The second equality follows by applying the duplication formula. This $N_{\Delta,0}$ is precisely the canonical $\mathrm{AdS}_2$ result~\cite{maldacena2016conformalsymmetrybreakingdimensional}. The remaining factor that contains the extra matching data reads
\begin{equation}
    \mathcal{Z}_H=\frac{\Gamma\qty(\Delta+a_1+a_0)\Gamma\qty(\Delta+a_1-a_0)}{\Gamma\qty(\Delta+2a_1)\Gamma\qty(\Delta)}e^{-\frac12\qty(\partial_a+\partial_{a_1})F}.
\end{equation}

Having fixed the normalization, we can now identify the coupling and operator in the notation introduced in subsection~\ref{sec:SchwarzianRG}. In particular, we identify the source
\begin{equation}
    J(\omega)=A_\omega.
\end{equation}

With this choice of source, we absorb the purely $\mathrm{AdS}_2$
normalization into the operator and the remaining matching factor
into the coupling:
\begin{equation}
    \mathcal O(\omega,\Lambda_0)
    =N_{\Delta,0}\,\widehat{\mathcal O}_{\Delta}(\omega),
    \qquad
    g(\omega,\Lambda_0)=\mathcal G_\omega\mathcal Z_H.
\end{equation}

Here $\Lambda_0$ is the reference radial cut-off scale introduced
in subsection~\ref{sec:SchwarzianRG}. These identifications specify
the matching convention at that scale, while the connection formulae
determine the scale-independent combination entering the rates. Note that although we do not write it explicitly, both $N_{\Delta,0}$ and $\mathcal{Z}_H$ depend on the BH parameters $M$ and $Q$, as well as on the parameters of the perturbation.

Ultimately, combining the normalization we have found~\cref{eq:HeunnormalizationRN} with the explicit expressions for the density of states and squared matrix elements \crefrange{eq:SchwarzianDensityStates}{eq:SchwarzianGammaproducts}, we can write the quantum-corrected greybody factor as
\begin{equation}
    P_q=Q_a\,P_c,
\end{equation}
where $P_c$ is the classical greybody factor given in \cref{eq:FullGreybodyfactorRN} and the quantum corrections are encoded in the factor
\begin{equation}
 Q_a
=\frac{E_b^{2a}(2\pi T_H)^{1-2a}}
     {2^{2a+1}\pi^2\omega_{\mathrm{eff}}}
\left|
\frac{\Gamma(1+2a_1)}
     {\Gamma(\frac12+a+2a_1)}
\right|^2
\left[
\mathcal H_a(E_i+\omega_{\mathrm{eff}},E_i)
-
\mathcal H_a(E_i-\omega_{\mathrm{eff}},E_i)
\right].
\label{eq:explicit_quantum_multiplier}
\end{equation}

The function $\mathcal{H}_a$ is defined as
\begin{equation}
\mathcal H_a(E_f,E_i)
=\Theta\qty(E_f)\sinh(2\pi s_f)
\Gamma\!\left(\frac12+a\pm i(s_f\pm s_i)\right)
,
\qquad
s_{i,f}=\sqrt{\frac{2E_{i,f}}{E_b}}.
\label{eq:explicit_schwarzian_kernel}
\end{equation}

More explicitly, writing the classical greybody factor in terms of the connection coefficient, this is equivalent to
\begin{equation}
P_q
=
\frac{E_b^{2a}(2\pi T_H)^{-1-2a}}
{2^{2a+3}\pi^2kr_+^2|C_{++}|^2}\left|
\frac{\Gamma(1+2a_1)}
     {\Gamma(\frac12+a+2a_1)}
\right|^2
\left[
\mathcal H_a(E_i+\omega_{\mathrm{eff}},E_i)
-
\mathcal H_a(E_i-\omega_{\mathrm{eff}},E_i)
\right].
\label{eq:explicit_quantum_greybody}
\end{equation}

Similarly to the classical computation, let us now look at the leading contribution to the normalization, as well to the quantum-corrected greybody factor. First, the connection coefficient can be approximated by the leading channel proportional to $ L^{-a}$:
\begin{equation}
    \abs{C_{++}}^2\approx\qty(8\pi kr_+^2T_H)^{-(2a+1)}e^{-\pi\Im (m_3)}\abs{\frac{\Gamma(1+2a_1)\Gamma(1+2a)\Gamma(2a)}{\Gamma(\frac{1}{2}+a_1\pm a_0+a)\Gamma(\frac{1}{2}-m_3+a)}}^2.
\end{equation}

So, after simplifying some factors, we find
\begin{equation}
    N_\Delta^2\abs{\mathcal{G}_\omega}^2\approx \frac{\qty(4kr_+^2)^{2a}e^{\pi\Im (m_3)}}{4\pi^2\Gamma(1+2a)}\abs{\frac{\Gamma(\frac{1}{2}+a_1\pm a_0+a)\Gamma(\frac{1}{2}-m_3+a)}{\Gamma(2a)\Gamma(\frac{1}{2}+a+2a_1)}}^2.
    \label{eq:Hypergeometricnormalization}
\end{equation}

Note that we have neglected the exponential with the derivatives of the instanton part of the free energy for the same reasons as the ones discussed in subsection~\ref{sec:RNclassicalgreybodyfactor}. Furthermore, if we keep only the leading terms in the small temperature expansion, we get the simplifications $\Gamma(1/2+a_1+a_0+a)/\Gamma(1/2+2a_1+a)\to 1$ and $\Gamma(1/2+a_1-a_0+a)\to\Gamma(1/2+a)$. Implementing these further simplifications, we precisely recover eq. (3.70) in \cite{Betzios:2025sct}:
\begin{equation}
    N_\Delta^2\abs{\mathcal{G}_\omega}^2\approx \frac{\qty(4kr_+^2)^{2a}e^{\pi\Im (m_3)}}{4\pi^2}\frac{\Gamma(\frac{1}{2}+a)^2\abs{\Gamma(\frac{1}{2}-m_3+a)}^2}{\Gamma(2a)^2\Gamma(1+2a)}.
\end{equation}

Using this leading contribution to the normalization, we can extract the leading order in the instanton expansion of the quantum-corrected greybody factor in an analogous fashion to the semiclassical case \cref{eq:HypergeometricGreybodyfactor}. So, keeping the leading channel and neglecting all the instanton corrections, \cref{eq:explicit_quantum_greybody} reduces to

\begin{equation}
\begin{aligned}
P_q\approx{}&
\frac{(4kr_+^2E_b)^{2a}e^{\pi\operatorname{Im}(m_3)}}
     {2^{2a+1}\pi^2}
\left|
\frac{
\Gamma(\frac12+a_1+a_0+a)
\Gamma(\frac12+a_1-a_0+a)
\Gamma(\frac12-m_3+a)}
{
\Gamma(1+2a)\Gamma(2a)
\Gamma(\frac12+a+2a_1)}
\right|^2
\\
&\times
\left[
\mathcal H_a(E_i+\omega_{\mathrm{eff}},E_i)
-
\mathcal H_a(E_i-\omega_{\mathrm{eff}},E_i)
\right],
\end{aligned}
\label{eq:leading_quantum_greybody}
\end{equation}

Here, as in the classical computation, the period $a$ must be evaluated at its zero instanton value $a^{(0)}=\sqrt{\frac14-u}$ for consistency.

\section{Results and comparison}\label{sec:plots}
We now plot the squared reflection coefficient, that is, one minus the greybody factor, including the various formulae for the greybody factor we have derived: 
\begin{itemize}
    \item \textit{Hypergeometric semiclassical}: the leading order approximation to the semiclassical greybody factor given by~\cref{eq:LeadingGreybodyfactorRN}.
    \item \textit{Hypergeometric quantum}: the quantum-corrected expression that uses the leading order approximation to the semiclassical computation as normalization given in~\eqref{eq:leading_quantum_greybody}.
    \item \textit{Heun semiclassical}: the exact classical greybody factor, given by~\cref{eq:GreybodyfactorRN}, truncated to a given order in the instanton expansion.
    \item \textit{Heun quantum}: the quantum-corrected greybody factor~\cref{eq:explicit_quantum_greybody} that uses the full Heun semiclassical result as normalization. 
\end{itemize}

In the latter case, the factor encoding the quantum corrections $Q_a$ is evaluated using the cosine-resummed version of $a$ and then multiplied by the semiclassical Heun result. The semiclassical Heun computation is carried out following the recipe outlined in appendix~\ref{appendix:CancellationPoles} for the connection coefficient to make sure the apparent poles in $u$ cancel. Lastly, in both the hypergeometric cases $a$ is replaced by its zero instanton expression $a^{(0)}=\sqrt{\frac14-u}$.

In the following plots, we consider the mass and charge of the BH to be of order $100$. This ensures the validity of the Schwarzian description for the quantum fluctuations. We also take the charge and mass of the perturbation to be small enough to ensure the existence of a frequency interval in which $\Delta$ is real.

\begin{figure}
    \centering
    \begin{subfigure}[b]{0.49\linewidth}
        \centering
        \includegraphics[width=\linewidth]{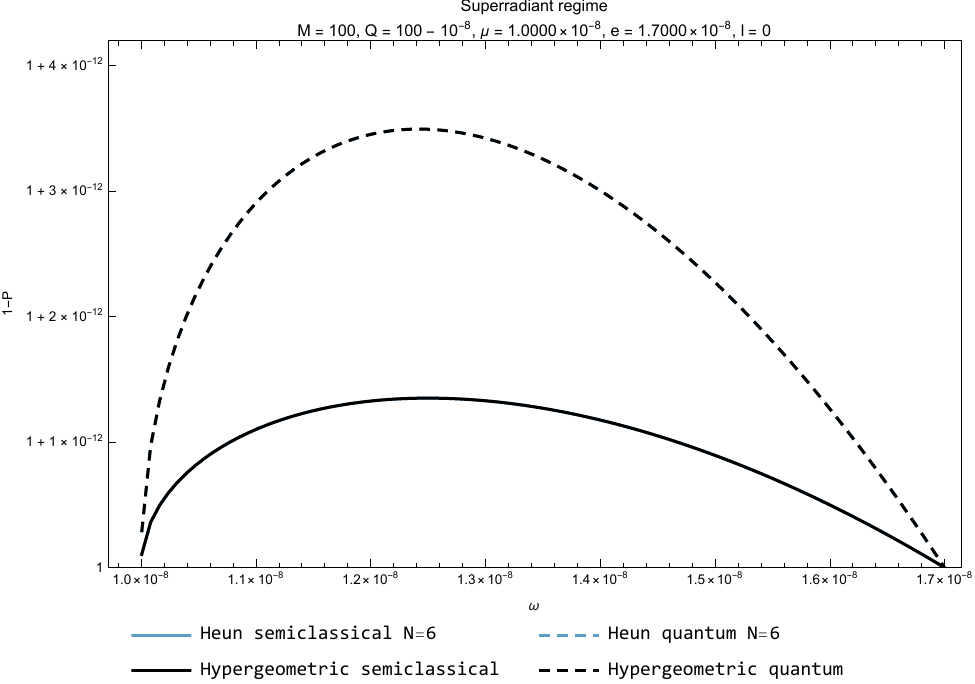}
        \caption{Superradiant regime}
        \label{fig:base_superradiance}
    \end{subfigure}
    \hfill
    \begin{subfigure}[b]{0.49\linewidth}
        \centering
        \includegraphics[width=\linewidth]{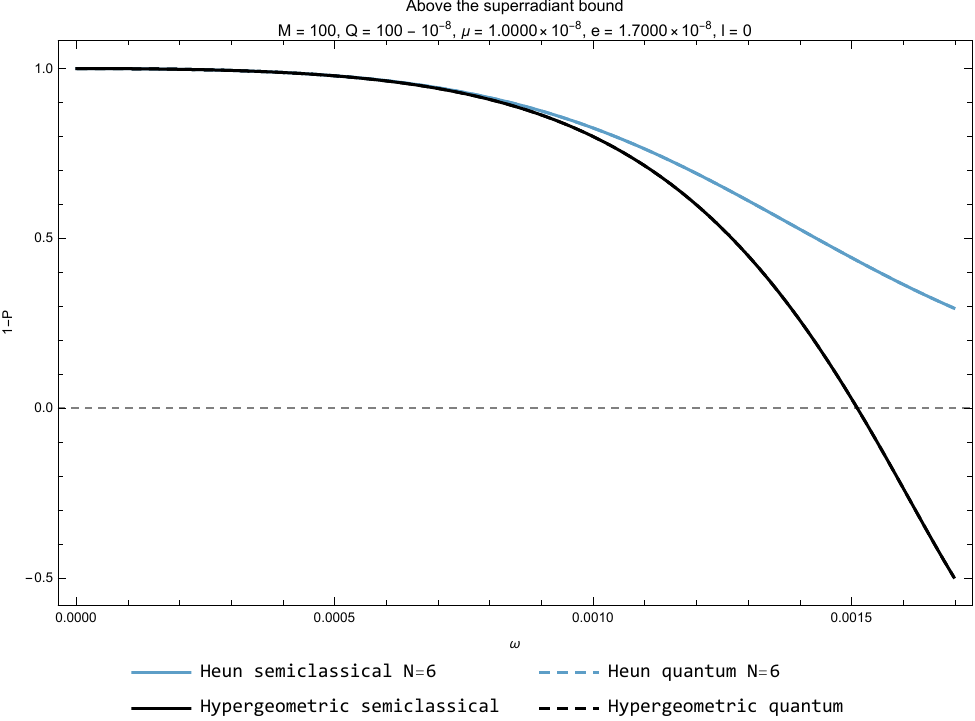}
        \caption{Above superradiance}
        \label{fig:base_above_superradiance}
    \end{subfigure}
    \caption{Reflection coefficient $\abs{\mathcal{R}}^2$ vs. $\omega$
    for $M=100$, $Q=100-10^{-8}$, $e=1.7\times10^{-8}$, $\mu=10^{-8}$, and $l=0$.}
    \label{fig:RN_greybody_varyingIN}
\end{figure}

Figure \ref{fig:RN_greybody_varyingIN} compares the semiclassical and quantum-corrected versions of the reflection coefficient, both for the hypergeometric approximation and the full Heun result. In the superradiant regime shown in figure~\ref{fig:base_superradiance}, the hypergeometric and Heun results are indistinguishable at this scale. This is in agreement with the fact that instanton corrections are weighted with powers of $L$, which is a small parameter for small frequencies. In contrast, we find a large enhancement of superradiant amplification produced by quantum corrections in this regime, in agreement with previous results~\cite{Betzios:2025sct,Emparan:2025qqf,Maulik:2025hax}.

As we increase the frequency and move out of the superradiant regime, the relative importance of the two corrections changes. As we see in figure~\ref{fig:base_above_superradiance}, in this regime the instanton corrections become increasingly relevant and eventually become more important than the quantum corrections. Consequently, even though the hypergeometric approximation correctly describes the behaviour in the low frequency regime, considering the instanton correction becomes necessary in order to get an accurate description at higher frequencies.

\begin{figure}
    \centering\includegraphics[width=.7\linewidth]{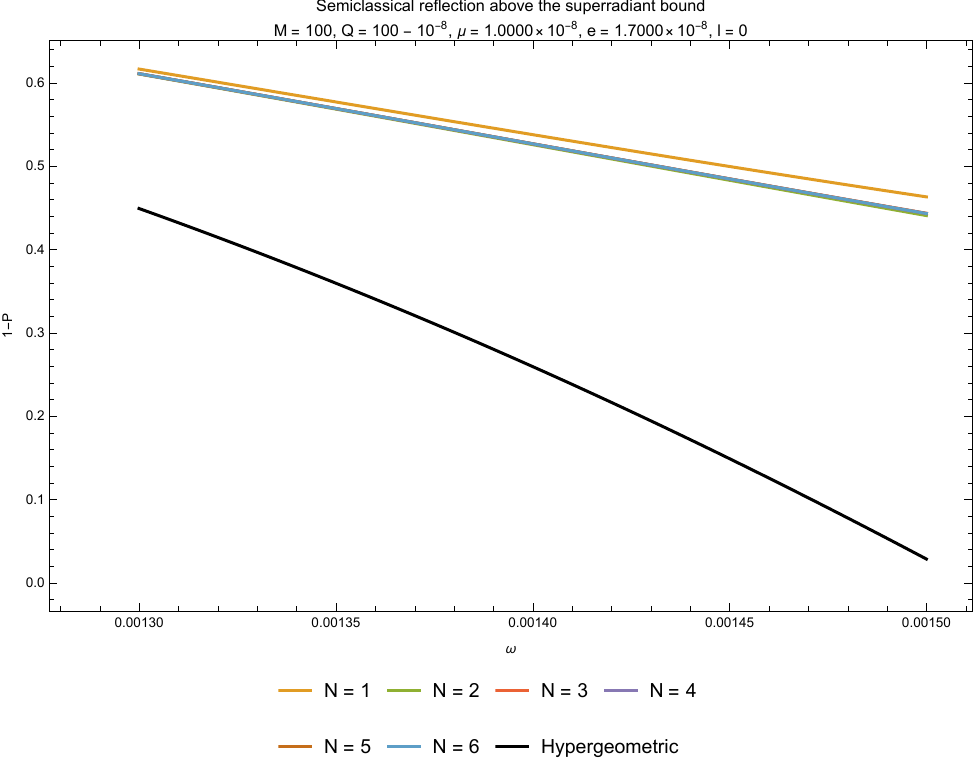}
    \caption{Zoom on the upper end of the frequency interval varying the number of instantons, denoted by N in the legend. Same numerical values as in figure~\ref{fig:RN_greybody_varyingIN}. Note that only the semiclassical results are displayed because the quantum corrections are not appreciable at this scale.}
    \label{fig:zoomed_above}
\end{figure}

To examine more closely the effect of each instanton order, in figure~\ref{fig:zoomed_above}, we focus on the upper end of the frequency interval shown in figure~\ref{fig:base_above_superradiance}. The inclusion of the first instanton gives the largest correction, while the second and third instanton corrections are progressively smaller. Higher order instanton corrections become indistinguishable and the associated curves overlap. For all the numerical values we have tested, the instanton expansion stabilizes within the first few orders. Having illustrated the effect of including different numbers of instantons in the computations, in the following plots we will show only the six instanton result against the hypergeometric approximation to avoid overcrowding the plots.

\begin{figure}
    \centering
    \begin{subfigure}[b]{0.49\linewidth}
        \centering
        \includegraphics[width=\linewidth]{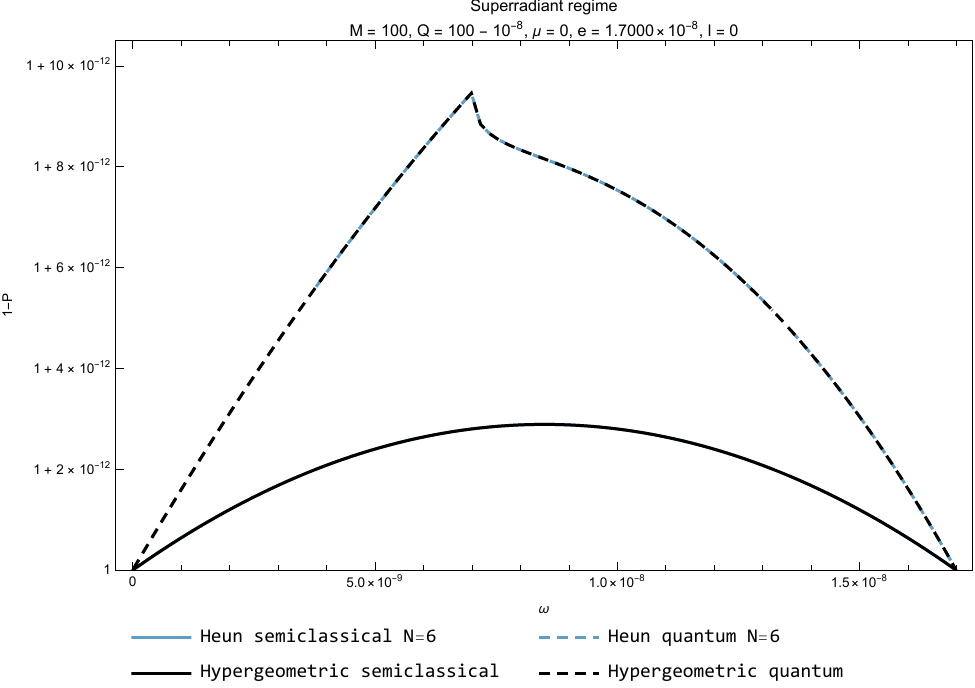}
        \caption{Massless perturbation}
        \label{fig:massless_superradiant}
    \end{subfigure}
    \hfill
    \begin{subfigure}[b]{0.49\linewidth}
        \centering
        \includegraphics[width=\linewidth]{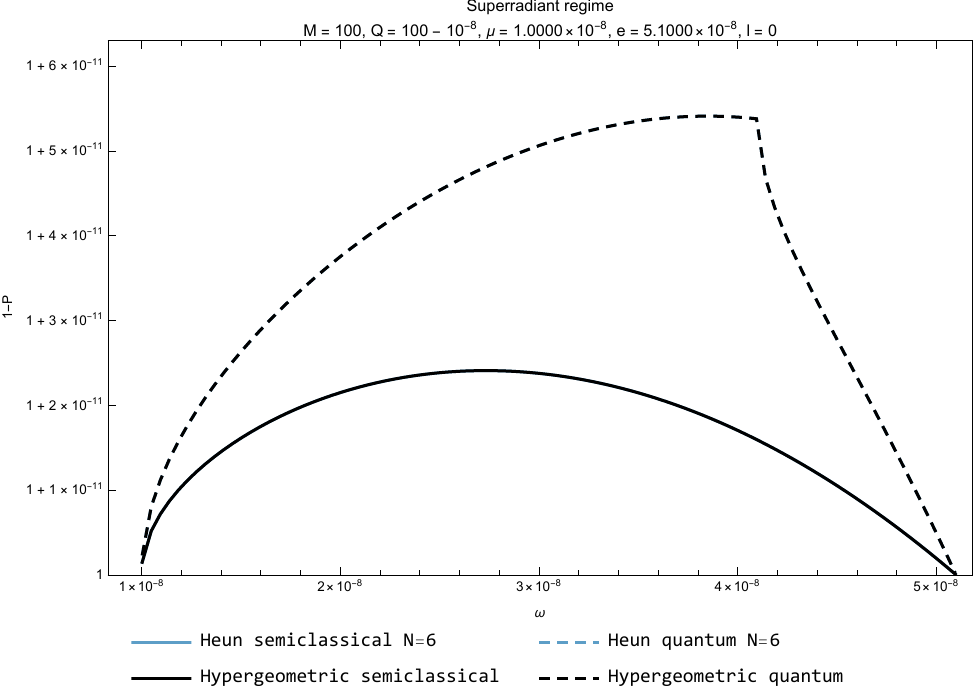}
        \caption{Large charge-to-mass ratio}
        \label{fig:large_charge_superradiant}
    \end{subfigure}

    \caption{Reflection coefficient $\abs{\mathcal{R}}^2$ vs. $\omega$ for (a) a massless perturbation and (b) a perturbation with a large charge-to-mass ratio.}
    \label{fig:RN_superradiant_special_cases}
\end{figure}

Figure~\ref{fig:RN_superradiant_special_cases} shows two additional cases. Figure \ref{fig:massless_superradiant} shows the reflection coefficient in the superradiant regime for a massless perturbation and figure \ref{fig:large_charge_superradiant} does so for a perturbation with large charge-to-mass ratio. In both cases the behaviour is similar to that observed in figure~\ref{fig:base_superradiance}: the instanton corrections remain negligible in the superradiant regime, while the quantum corrections produce a large amplification of the reflection coefficient. The quantum-corrected curves also show some additional features due to the step functions present in the Schwarzian density of 
states. Although we do not show the plots above superradiance, they are both essentially identical to the result shown in figure \ref{fig:base_above_superradiance}, with the effects of the instanton corrections dominating over the quantum corrections. This confirms that the importance of including instanton corrections once we move beyond lower frequencies is not restricted to the choice of parameters in figure~\ref{fig:RN_greybody_varyingIN}. 

\begin{figure}
    \centering

    \begin{subfigure}[b]{0.49\linewidth}
        \centering
        \includegraphics[width=\linewidth]{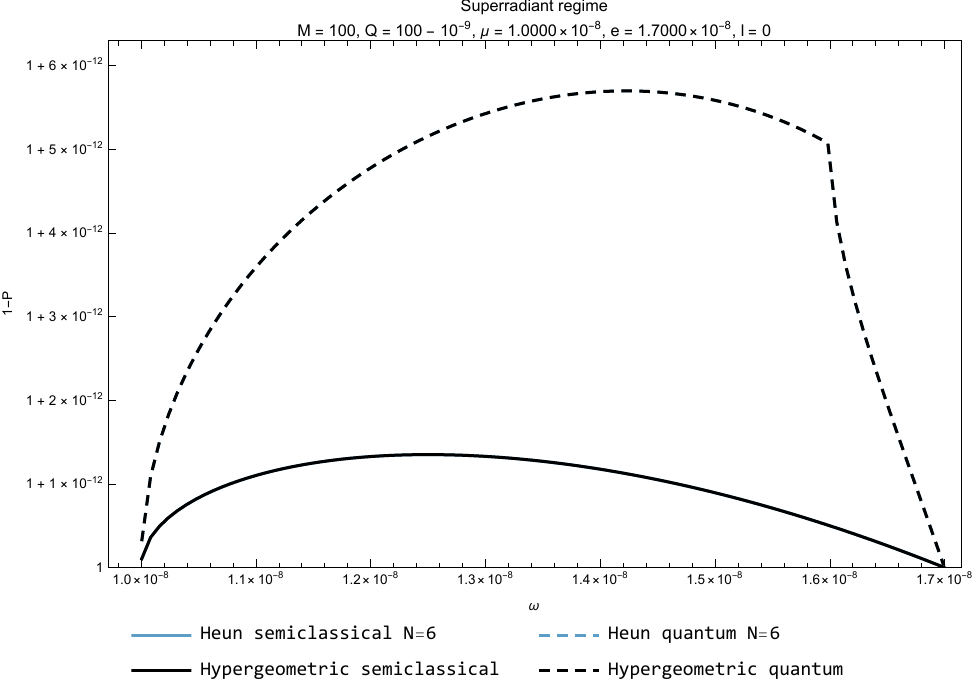}
        \caption{$Q=100-10^{-9}$ Superradiant regime.}
        \label{fig:RN_superradiant_Q0999}
    \end{subfigure}
    \hfill
    \begin{subfigure}[b]{0.49\linewidth}
        \centering
        \includegraphics[width=\linewidth]{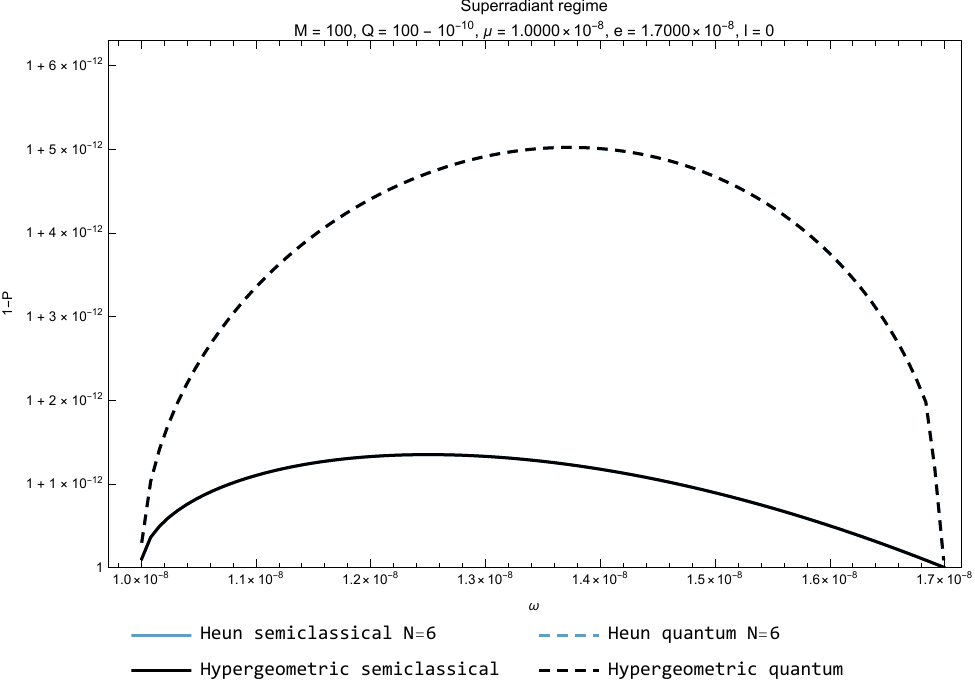}
        \caption{$Q=100-10^{-10}$ Superradiant regime.}
        \label{fig:RN_superradiant_Q09999}
    \end{subfigure}

    \vspace{0.4cm}

    \begin{subfigure}[b]{0.48\linewidth}
        \centering
        \includegraphics[width=\linewidth]{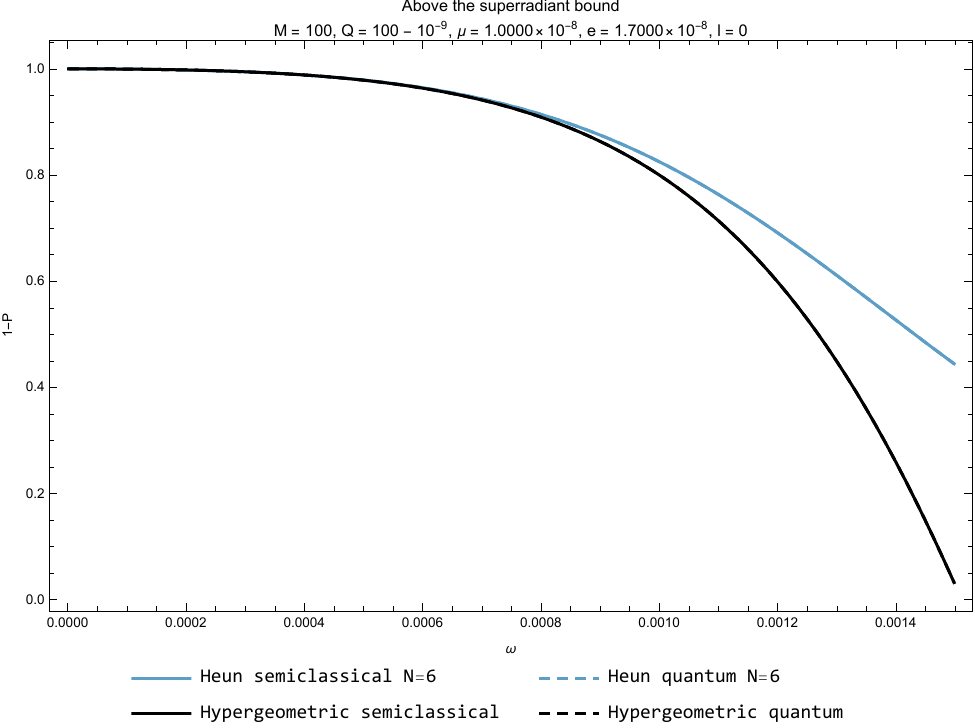}
        \caption{$Q=100-10^{-9}$ Above superradiance.}
        \label{fig:RN_above_Q0999}
    \end{subfigure}
    \hfill
    \begin{subfigure}[b]{0.48\linewidth}
        \centering
        \includegraphics[width=\linewidth]{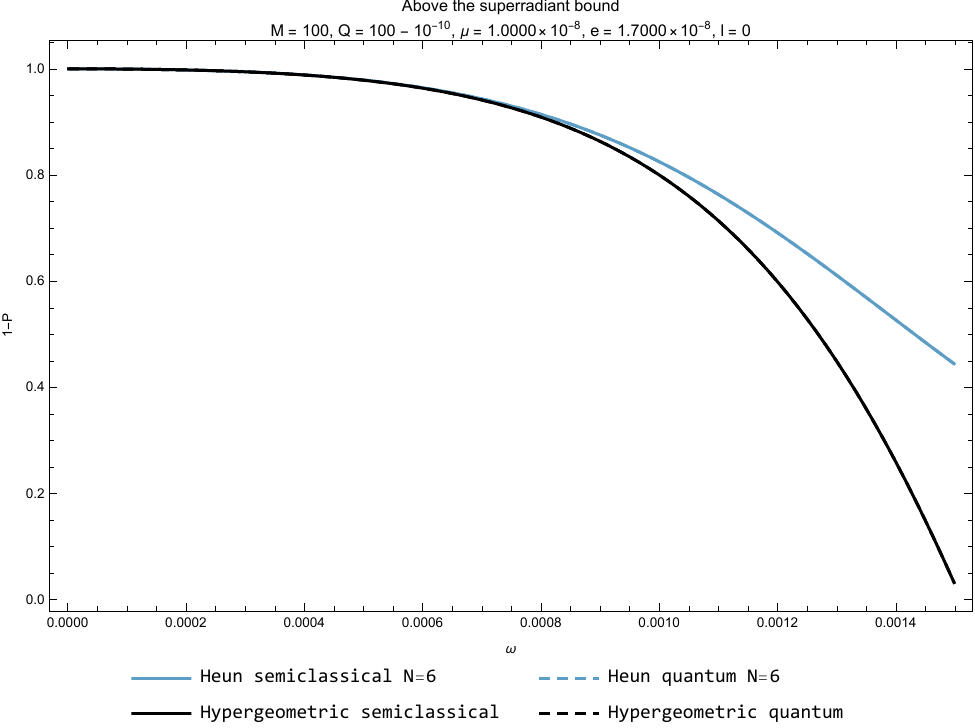}
        \caption{$Q=100-10^{-10}$ Above superradiance.}
        \label{fig:RN_above_Q09999}
    \end{subfigure}
    \caption{Reflection coefficient in the superradiant regime (top) and above the superradiant threshold (bottom), for $M=100$, $e=1.7\times10^{-8}$, $\mu=10^{-8}$, and $l=0$. Black and blue curves correspond to the hypergeometric approximation and the Heun result at six instantons, respectively. Solid and dashed lines represent semiclassical and quantum results, respectively.}
    \label{fig:RN_Q_comparison}
\end{figure}

We now study the effects of considering more extremal BHs in figure~\ref{fig:RN_Q_comparison}, keeping all other parameters fixed. As shown in the upper subplots, quantum corrections become larger in the superradiant regime as we get closer to extremality, in agreement with the existing literature. Meanwhile, instanton corrections remain negligible in this regime. For higher frequencies, as we see in the lower subplots, we recover the behaviour observed in the previous cases, where the instanton corrections become more significant than the quantum corrections. 

Interestingly, for sufficiently high frequencies, the hypergeometric approximation results in an unphysical negative reflection coefficient, while the Heun result remains positive. This further illustrates the limitations of the former approximation in this regime, making clear that the inclusion of the Heun result remains necessary to describe the reflection coefficient at higher frequencies, even for more extremal BHs.

As a brief technical comment, let us mention that, as explained in appendix~\ref{appendix:CancellationPoles}, the computation of the connection coefficient needed for the greybody factor shown in all these plots has been carried out by implementing the truncation that makes the pole at $u=0$ cancel.

\FloatBarrier

\clearpage

\etocsettocdepth.toc{section}
\appendix

\section{Reissner-Nordström potential}\label{appendix:potentialRN}

Potential for the radial equation in the case of a massive, charged scalar in the RN background:

\begin{equation}
\begin{aligned}
    V_0&=\frac{1}{4(M^2-Q^2)}\Big[8M^4\omega^2-8M^3\omega\left(eQ+\omega\sqrt{M^2-Q^2}\right)+M^2\left(1+2Q((e^2-4\omega^2)Q+4e\omega\sqrt{M^2-Q^2})\right)\\&+2MQ^2\left(3eQ\omega+(2\omega^2-e^2)\sqrt{M^2-Q^2}\right)-Q^2\left(1+Q((e^2-\omega^2)Q+2e\omega\sqrt{M^2-Q^2})\right)\Big];\\
    V_1&=\frac{1}{M^2-Q^2}\Big[e^2Q^2\left(Q^2-M(M-\sqrt{M^2-Q^2})\right)-\mu^2(M^2-Q^2)\left(Q^2-2M(M-\sqrt{M^2-Q^2})\right)\\
    &+3eQ\omega\left(2M(M^2-Q^2)+\sqrt{M^2-Q^2}(Q^2-2M^2)\right)+2M\sqrt{M^2-Q^2}\omega^2(4M^2-3Q^2)\\
    &+-2\omega^2\left(4M^4-5M^2Q^2+Q^4\right)\Big]+\lambda;\\
    V_2&=-6\omega\left[eQ(M-\sqrt{M^2-Q^2})+\omega\left(Q^2-2M(M-\sqrt{M^2-Q^2})\right)\right]\\
    &+e^2Q^2+\mu^2\left(5Q^2-6M(M-\sqrt{M^2-Q^2})\right)-\lambda;\\
    V_3&=-4\Big[\mu^2\left(2Q^2-M(2M-\sqrt{M^2-Q^2})\right)+\omega\left(eQ\sqrt{M^2-Q^2}-2\omega(Q^2-M(M-\sqrt{M^2-Q^2}))\right)\Big];\\
    V_4&=4(M^2-Q^2)(\mu^2-\omega^2).    
\end{aligned}
\end{equation}

\section{Confluent Heun equation and its connection coefficients}\label{appendix:Heun_equation}

In this appendix, we recall and summarize some of the results obtained in \cite{Bonelli:2022ten} regarding the solutions of the Confluent Heun equation and their connection coefficients, also fixing the normalization of the solutions that we will use throughout the rest of the paper. First, we write the differential equation in its normal form

\begin{equation}
    \left[\partial_z^2-\frac{L^2}{4}+\frac{m_3L}{z}+\frac{u-\frac{1}{2}+a_0^2+a_1^2}{z(z-1)}+\frac{\frac{1}{4}-a_1^2}{(z-1)^2}+\frac{\frac{1}{4}-a_0^2}{z^2}\right]\psi=0.\label{eq:confluentHeunCFTparam}
\end{equation}

In addition to the parameters explicitly appearing in the differential equation, the connection formulae we will use are written in terms of the parameter $a$. This is obtained by solving perturbatively in $L$ the Matone relation
\begin{equation}
    u=\frac14-a^2+L\partial_LF.
    \label{eq:Matonerelation}
\end{equation}

Here, $F$ denotes the instanton part of the NS free energy that can be computed as a series in $L$ via instanton counting~\cite{nekrasov2002seibergwittenprepotentialinstantoncounting,BFMT2003}. See appendix~\ref{appendix:F_and_a_3instanton} for its expression up to order $L^3$. The local solutions around $z=1$ behave as
\begin{equation}
    \psi^{(1)}_\theta=(z-1)^{\frac12+\theta a_1}\qty(1+\mathcal{O}(z-1))
\end{equation}
and the solutions around $z=\infty$ as
\begin{equation}
    \psi^{(\infty)}_\theta=e^{\theta\frac{Lz}{2}}z^{-\theta m_3}\qty(1+\mathcal{O}\qty(z^{-1})).
\end{equation}

The two sets of solutions are related by the connection formula
\begin{equation}
    \psi^{(1)}_\theta=\sum_{\theta'=\pm}C_{\theta\theta'}\psi^{(\infty)}_{\theta'},
\end{equation}
where the connection coefficients are given by
\begin{equation}
    C_{\theta\theta'}=\sum_{\sigma=\pm}\frac{\Gamma(1+2\theta a_1)\Gamma(1-2\sigma a)\Gamma(-2\sigma a)(\theta'L)^{-\frac{1}{2}-\theta'm_3+\sigma a}e^{\frac{1}{2}(-\sigma\partial_a+\theta\partial_{a_1}-\theta'\partial_{m_3})F}}{\Gamma(\frac{1}{2}+\theta a_1+a_0-\sigma a)\Gamma(\frac{1}{2}+\theta a_1-a_0-\sigma a)\Gamma(\frac{1}{2}-\theta'm_3-\sigma a)}.
    \label{eq:connectionconfluentHeun}
\end{equation}

We will also make use of the solutions expanded in the intermediate region defined by $\abs{z}\gg1$ while $\abs{Lz}\ll1$:
\begin{equation}
    \psi^{(\mathrm{int})}_\theta(z)=\left(\frac{1}{z}\right)^{-\frac{1}{2}+\theta a}\qty(1+\mathcal{O}\qty(z^{-1},Lz)).
    \label{eq:solsintermediate}
\end{equation}

This last set of solutions is related to the solutions around $z=1$ by the connection formula 
\begin{equation}
    \psi^{(1)}_\theta=\sum_{\theta'=\pm}\tilde C_{\theta\theta'}\psi_{\theta'}^{(\mathrm{int})}=\sum_{\theta'=\pm}e^{\frac{1}{2}(\theta\partial_{a_1}-\theta'\partial_a)F}\frac{\Gamma(1+2\theta a_1)\Gamma(-2\theta' a)}{\prod_{\sigma=\pm}\Gamma(\frac{1}{2}+\theta a_1-\theta'a+\sigma a_0)}\psi_{\theta'}^{(\mathrm{int})}.\label{eq:connection1tointermediate}
\end{equation}

\section{Cancellation of poles}\label{appendix:CancellationPoles}

In this appendix, we want to show the non-trivial cancellation of poles that takes place in the computation of the connection coefficients. The apparent poles cancel between the leading and subleading channels. 

These poles appear in the expression for $F$ at $a_n=\pm\frac{n}{2}$, with $n\in\mathbb Z^+$ \cite{Gorsky_2018}. The connection coefficients are invariant under $a\to-a$, so we will focus on the branch $\rm{Re}\,a>0$ without loss of generality. These poles first appear at order $L^n$ and the leading order behaviour of $F$ close to each of them is
\begin{equation}
    F\sim\frac{R_n(a_1,a_0,m_3)L^n}{2a-n}+\mathcal{O}\qty(L^{n+1}),
\end{equation}
where $R_n(a_1,a_0,m_3)$ is some polynomial of order $n$ in each of the parameters $a_1$, $a_0$ and $m_3$. These poles were already studied in the gravitational setup for Kerr in \cite{Bautista:2023sdf}. In particular, it was shown how for a particular observable the contributions to the pole from the near and far zones, equivalently leading and subleading channels, cancel. However, here we provide a general proof of the cancellation at the level of the connection coefficients. We do so once and for all using the gauge theory parameters, so the lessons we extract can be applied to any physical problem introducing the corresponding dictionary. One crucial point is that one should express all the quantities in terms of $u$ instead of $a$ because this is the parameter that actually appears in the differential equation. Given the Matone relation~\cref{eq:Matonerelation}, the poles in $a_n$ are mapped to poles at $u_n=\frac14-\qty(\frac{n}{2})^2$.

In particular, we will focus on the pole that appears around $u=0$ already at one instanton and the pole at $u=-2$ that appears at 3 instantons. We focus on these particular poles because, after substituting the gravitational dictionaries, these are related to poles near the physical values $l=0$ and $l=1$.  

The goal in this appendix is therefore to highlight the importance of truncating consistently all the involved quantities in both channels. Failing to do so would make the apparent poles not cancel between the leading and subleading channels, rendering the numerical evaluation of the physical quantities that are computed from the connection coefficients completely unreliable.

The first step is to split the connection coefficient into the leading and subleading channels:
\begin{equation}
    C_{++}=C_{\mathrm{lead}}\qty(1+\mathcal{K}),\label{eq:splittingCC}
\end{equation}
where
\begin{equation}
    C_{\mathrm{lead}}=\frac{L^{-\frac{1}{2}-m_3-a}e^{\frac{1}{2}(\partial_{a_1}-\partial_{m_3}+\partial_a)F}\Gamma\qty(1+2a_1)\Gamma\qty(1+2a)\Gamma\qty(2a)}{\Gamma\qty(\frac{1}{2}+a_1+a_0+a)\Gamma\qty(\frac{1}{2}+a_1-a_0+a)\Gamma\qty(\frac{1}{2}-m_3+a)}
\end{equation}
is the leading channel, and
\begin{equation}
    \mathcal{K}=L^{2a}e^{-\partial_aF}\frac{\Gamma\qty(1-2a)\Gamma\qty(-2a)\Gamma\qty(\frac{1}{2}+a_1+a_0+a)\Gamma\qty(\frac{1}{2}+a_1-a_0+a)\Gamma\qty(\frac{1}{2}-m_3+a)}{\Gamma\qty(1+2a)\Gamma\qty(2a)\Gamma\qty(\frac{1}{2}+a_1+a_0-a)\Gamma\qty(\frac{1}{2}+a_1-a_0-a)\Gamma\qty(\frac{1}{2}-m_3-a)}.
\end{equation}
is the ratio of the subleading and leading channels. Note that this splitting in leading and subleading channels assumes that $\mathrm{Re}\, a>0$ such that $\abs{L^{-a}}\gg \abs{L^a}$ for $\abs{L}\ll1$. Given this splitting, the log of the connection coefficient will be computed as
\begin{equation}
    \log C_{++}=\log C_{\mathrm{lead}}+\log\qty(1+\mathcal{K}).\label{eq:splittinglogconnectioncoeff}
\end{equation}

The log of the leading channel is computed directly as
\begin{equation}
\begin{aligned}
    \log C_{\mathrm{lead}}=&
    \qty(-\frac{1}{2}-m_3-a)\log L+\frac{1}{2}\qty(\partial_{a_1}F-\partial_{m_3}F+\partial_aF)\\+&\log\qty(\frac{\Gamma\qty(1+2a_1)\Gamma\qty(1+2a)\Gamma\qty(2a)}{\Gamma\qty(\frac{1}{2}+a_1+a_0+a)\Gamma\qty(\frac{1}{2}+a_1-a_0+a)\Gamma\qty(\frac{1}{2}-m_3+a)}).
\end{aligned}
\end{equation}

This will be truncated to the chosen power of $L$, which we denote $N_I$. To consistently truncate the second contribution to the log, we have to study more carefully $\mathcal{K}$. If we write 
\begin{equation}
    a=a^{(0)}+\delta a,
\end{equation}
where $a^{(0)}=\sqrt{\frac14-u}$ and $\delta a$ contains the corrections in $L$ to $a$, we can write
\begin{equation}
    \mathcal{K}=L^{2a^{(0)}}\mathcal{K}_0e^{\delta K}.
\end{equation}

Here $\mathcal{K}_0$ represents all the $L$-independent terms of $\mathcal{K}$, and $e^{\delta K}$ captures all the corrections in $L$, except the leading power that we have explicitly factored out. Then, the truncation of the Taylor series of $\log\qty(1+\mathcal{K})$ will be
\begin{equation}
    \sum_{j=1}^{N_K}\frac{(-1)^{j+1}}{j}L^{2a^{(0)}j}\mathcal{K}_0^je^{j\delta K}.
\end{equation}

Therefore, if we truncate the instanton expansion to order $N_I$, we will have to truncate the expansion of this log to order $N_K=\lfloor\frac{N_I}{2a^{(0)}}\rfloor$, and each term $e^{j\delta K}$ must be expanded to order $N-2a^{(0)}j$ in $L$. For the cases we are interested in this means:

\begin{itemize}
    
    \item Around $u=0$: one should keep all the terms up to order $L^{N_I}$, expand the log to order $N_K=N_I$ and expand each of the terms $e^{j\delta K}$ to order $N_I-j$.
    \item Around $u=-2$: one should keep all the terms up to order $L^{N_I}$, expand the log to order $N_K=\lfloor \frac{N_I}{3}\rfloor$ and expand each of the terms $e^{j\delta K}$ to order $N_I-3j$.
\end{itemize}

\subsection{Pole at $u=0$}
We begin by studying the pole at $u=0$. In this case, as argued above, we must expand $\log\qty(1+\mathcal{K})$ to the same order in $\mathcal{K}$ as the order to which we decide to truncate the instanton series:
\begin{equation}
    \log\qty(1+\mathcal{K})\longrightarrow\sum_{n=1}^{N_I}(-1)^{n+1}\frac{\mathcal{K}^n}{n}.
\end{equation}

The next step is to compute $a$ in terms of $u$ to the desired number of instantons, and then expand all the quantities around the pole at $u=0$. Let us show it explicitly for 1 instanton:
\begin{equation}
    a=\frac12\sqrt{1-4u}+\frac{a_0^2-a_1^2+u}{2\sqrt{1-4u}u}L m_3+\mathcal{O}\qty(L^2).
\end{equation}

For technical reasons, it is convenient to parametrise $u=\frac14-\qty(\frac12+\epsilon)^2=-\epsilon(\epsilon+1)$. Note that the pole remains at $\epsilon=0$. The expression for $a$ then becomes:
\begin{equation}
    a=\frac12+\epsilon+\frac{ \left(-a_0^2+a_1^2+\epsilon^2+\epsilon\right)}{2 \epsilon \left(2 \epsilon^2+3 \epsilon+1\right)}Lm_3.
\end{equation}

Analogously, the expression for $F$ is
\begin{equation}
    F=\frac{\left(1-4a^2+4a_0^2-4a_1^2\right)}
{2\left(1-4a^2\right)}L m_3.
\end{equation}

We remark that the derivatives of $F$, in particular $\partial_aF$, must be computed in terms of the gauge theory/CFT variables, and only at the end can we substitute the expansion of $a$ in terms of $u$ or $\epsilon$. We now substitute these expressions into the various quantities involved in the log of the leading channel and expand around $\epsilon=0$ (the following expressions are given up to $\mathcal{O}\qty(\epsilon^1)$ terms):
\begin{align}
    a\log L&=-\frac{\qty(a_0^2-a_1^2)m_3 L\log L}{2\epsilon}+\frac{1}{2}\left(1+L m_3\left(1+3a_0^2-3a_1^2\right)\right)\log L,\\
    \partial_{a_1}F&=\frac{a_1 Lm_3}{\epsilon}-a_1 Lm_3,\\
    \partial_{m_3}F&=\frac{\qty(a_1^2-a_0^2)L}{2\epsilon}+\frac{L}2\qty(1+a_0^2-a_1^2),\\
    \partial_aF&=\frac{\qty(a_0^2-a_1^2)m_3L}{2\epsilon^2}+\frac12\qty(a_1^2-a_0^2)Lm_3.
\end{align}

The $\Gamma$-functions in the leading channel contribute with a combined factor
\begin{equation}\hspace{-1cm}
\begin{aligned}
    &\frac{\qty(a_0^2-a_1^2)m_3L}{2\epsilon}\qty(-2+4\gamma_E+\psi(1+a_1+a_0)+\psi(1+a_1-a_0)+\psi(1-m_3))\\
    -&\log\Gamma(1-a_0+a_1)
    -\log\Gamma(1+a_0+a_1)
    -\log\Gamma(1-m_3)\\
    +&\frac{L m_3}{2}
    \Bigg[
    \left(1+3(a_0^2-a_1^2)\right)
    \Big(
    2-4\gamma_{ E}
    -\psi(1-a_0+a_1)
    -\psi(1+a_0+a_1)
    -\psi(1-m_3)
    \Big)\\
    -&\frac{a_0^2-a_1^2}{3}
    \Big(
    -12+4\pi^2
    -3\psi^{(1)}(1-a_0+a_1)
    -3\psi^{(1)}(1+a_0+a_1)
    -3\psi^{(1)}(1-m_3)
    \Big)
    \Bigg].
\end{aligned}
\end{equation}
where $\gamma_E$ is the Euler–Mascheroni constant and $\psi(z)=\frac{\Gamma'(z)}{\Gamma(z)}$ is the digamma function. Overall, the contribution of the leading part is (again, dropping all the terms of order $\epsilon$ and higher):
\begin{equation}\hspace{-1cm}
\begin{aligned}
\log C_{\mathrm{lead}} &=\frac{(a_0^2-a_1^2)L m_3}{4\epsilon^2}
+\frac{L\left(a_0^2-a_1^2+2a_1m_3\right)}{4\epsilon}\\
&+\frac{(a_0^2-a_1^2)L m_3}{2\epsilon}
\left(
-2+4\gamma_{ E}+\log L
+\psi(1-a_0+a_1)
+\psi(1+a_0+a_1)
+\psi(1-m_3)
\right)\\
&+\log\Gamma(1+2a_1)
-\log\Gamma(1-a_0+a_1)
-\log\Gamma(1+a_0+a_1)
-\log\Gamma(1-m_3)\\
&-(1+m_3)\log L
-\frac{L}{4}\left(1+a_0^2-a_1^2+2a_1m_3\right)\\
&-\frac{Lm_3}{2}
\Bigg\{
\left[1+3(a_0^2-a_1^2)\right]
\Big[
-2+4\gamma_{E}+\log L
+\psi(1-a_0+a_1)+\psi(1+a_0+a_1)
+\psi(1-m_3)
\Big]\\
&+\frac{a_0^2-a_1^2}{3}
\Big[
-12+4\pi^2
-3\psi^{(1)}(1-a_0+a_1)-3\psi^{(1)}(1+a_0+a_1)
-3\psi^{(1)}(1-m_3)
\Big]
\Bigg\}.
\end{aligned}
\end{equation}

Where $\psi^{(1)}(z)=\psi'(z)$. At one instanton, to compute the subleading effects we simply truncate the log as
\begin{equation}
    \log\qty(1+\mathcal{K})\longrightarrow \mathcal{K}
\end{equation}
and we expand it around $\epsilon=0$ after substituting the expression for $a$. The resulting contribution to the apparent pole is
\begin{equation}\hspace{-1cm}
\begin{aligned}
\log\qty(1+\mathcal{K})={}&
-\frac{(a_0^2-a_1^2)Lm_3}{4\epsilon^2}
+\frac{(-a_0^2+a_1^2+2a_1m_3)L}{4\epsilon}
+\frac{(a_0^2-a_1^2)Lm_3}{4\epsilon}
\Big(
4-8\gamma_E
-\pi\cot(\pi m_3)
\\
&-2\log L
-2\psi(-a_0+a_1)
-2\psi(a_0+a_1)
-\psi(1-m_3)
-\psi(m_3)
\Big)
\\
&-\frac{(a_0^2-a_1^2)Lm_3}{2}
\Big(
-2+4\gamma_E+\log L
+\psi(1-a_0+a_1)
+\psi(1+a_0+a_1)
+\psi(1-m_3)
\Big)^2
\\
&-\frac{(a_0^2-a_1^2)L}{2}
\Big(
-2+4\gamma_E+\log L
+\psi(1-a_0+a_1)
+\psi(1+a_0+a_1)
+\psi(1-m_3)
\Big)
\\
&-a_1Lm_3
\Big(
-2+4\gamma_E+\log L
+\psi(1-a_0+a_1)
+\psi(1+a_0+a_1)
+\psi(1-m_3)
\Big)
\\
&-(a_0^2-a_1^2)Lm_3
-a_1L
+\frac{Lm_3}{4}.
\end{aligned}
\end{equation}

Using the reflection identity $\psi(1-z)-\psi(z)=\pi\cot(\pi z)$, we see that this last contribution to the pole exactly cancels that of the leading channel, and hence there is no pole at $u=0$. Even though we decide not to include the formulae for the various contributions at higher instanton orders because they rapidly become extremely large, we have checked the cancellation explicitly up to 4 instantons.

\subsection{Pole at $u=-2$}
The study of this second pole we consider is based on the same splitting of the connection coefficient introduced in \cref{eq:splittingCC}. However, in this case it is convenient to use the following parametrization $u=\frac14-\qty(\frac32+\epsilon)^2=-2-3\epsilon-\epsilon^2$. The pole at $u=-2$ only starts to appear in the 3 instanton terms and higher. Therefore, we will compute $a$ and $F$ to three instantons to show the first non-trivial cancellations. Making use of the expressions for $F$ and $a$ in appendix \ref{appendix:F_and_a_3instanton}, we compute the various components of the log of the leading channel expanded around $\epsilon=0$. Here we only show the terms contributing to the pole:

\begin{align}
    a\log L&=-\frac{(a_0^2-a_1^2)
\left(1-(a_0+a_1)^2\right)
\left(1-(a_0-a_1)^2\right)m_3
(m_3^2-1)L^3\log L}
{288\epsilon},\\
    \partial_{a_1}F&=\frac{a_1\left(1-4a_1^2+3(a_0^2-a_1^2)^2\right)
m_3(m_3^2-1)L^3}
{144\epsilon},\\
    \partial_{m_3}F&=-\frac{(a_0^2-a_1^2)
\left(1-(a_0+a_1)^2\right)
\left(1-(a_0-a_1)^2\right)
(3m_3^2-1)L^3}
{288\epsilon},\\
    \partial_aF&=\frac{(a_0^2-a_1^2)
\left(1-(a_0+a_1)^2\right)
\left(1-(a_0-a_1)^2\right)
m_3(m_3^2-1)L^3}
{288\epsilon^2}.
\end{align}

Similarly, all the $\Gamma$-functions in the leading channel contribute the following terms to the pole
\begin{equation}
\begin{aligned}
    &\frac{1}
{864\epsilon}(a_0^2-a_1^2)
\left(1-(a_0+a_1)^2\right)
\left(1-(a_0-a_1)^2\right)
m_3(m_3^2-1)L^3\\&\times
\left(
-20+12\gamma_{E}
+3\psi(2-a_0+a_1)
+3\psi(2+a_0+a_1)
+3\psi(2-m_3)
\right).
\end{aligned}
\end{equation}

Finally, the contribution of the subleading log to the pole is
\begin{equation}\hspace{-1cm}
    \begin{aligned}
\log\qty(1+\mathcal{K})=&-\frac{(a_0^2-a_1^2)
\left(1-(a_0+a_1)^2\right)
\left(1-(a_0-a_1)^2\right)
m_3(m_3^2-1)L^3}
{576\epsilon^2}\\
&-\frac{(a_0^2-a_1^2)
\left(1-(a_0+a_1)^2\right)
\left(1-(a_0-a_1)^2\right)
m_3(m_3^2-1)L^3}
{1728\epsilon}\\
&\times\Big[
-40+24\gamma_{E}+6\log L
+3\psi(-1-a_0+a_1)
+3\psi(2-a_0+a_1)\\
&+3\psi(-1+a_0+a_1)
+3\psi(2+a_0+a_1)
+3\psi(-1-m_3)
+3\psi(2-m_3)
\Big].
\end{aligned}\label{eq:log1+K_u_to-2}
\end{equation}

To verify the full cancellation, we must use the recurrence formula for the digamma function $\psi(1+z)=\psi(z)+\frac{1}{z}$. Using it iteratively, we derive the needed relation $\psi(-1+z)=\psi(2+z)-\frac{1}{1+z}-\frac{1}{z}-\frac{1}{-1+z}$. Applying this identity to the terms $\psi(-1+a_0+a_1)$, $\psi(-1-a_0+a_1)$ and $\psi(-1-m_3)$ in \cref{eq:log1+K_u_to-2}, we see that all the contributions to the would-be pole actually cancel. We have checked this explicitly up to 6 instantons, the fourth order at which non-trivial cancellations happen. However, as in the previous case, the expressions become too large and we decide not to show them.

\section{Expressions for $F$ and $a$ up to 3 instantons}\label{appendix:F_and_a_3instanton}

Here we report for completeness the expressions for both $F$ and $a$ computed up to order $L^3$.

\begin{align}
F&=\frac{(4a^2-4a_0^2+4a_1^2-1)m_3}{2(4a^2-1)}L
\nonumber\\
&-\frac{L^2}{256(a^2-1)(4a^2-1)^3}
\Big[
256a^8+256a^6(-2+2a_0^2+2a_1^2+m_3^2)
+16a_0^4(-3+28m_3^2)
\nonumber\\
&
-96a^4\big(
-3+8a_0^4+8a_1^4+2m_3^2+4a_1^2(1+4m_3^2)
+a_0^2(4-16a_1^2+16m_3^2)
\big)
\nonumber\\
&
+(4a_1^2-1)\big(
-5+4m_3^2+4a_1^2(-3+28m_3^2)
\big)
-8a_0^2\big(
1+12m_3^2+4a_1^2(-3+28m_3^2)
\big)
\nonumber\\
&
+16a^2\big(
-4+3m_3^2+6a_1^2(1+8m_3^2)
+8a_0^4(3+10m_3^2)+8a_1^4(3+10m_3^2)
\nonumber\\
&
+a_0^2(6+48m_3^2-16a_1^2(3+10m_3^2))
\big)
\Big]
\nonumber\\
&+\frac{(a_0^2-a_1^2)m_3L^3}
{48(a^2-1)(4a^2-9)(4a^2-1)^5}
\Big[
3072a^{10}+a_0^4(272-1856m_3^2)
\nonumber\\
&
-256a^8(19+40a_0^2+40a_1^2+20m_3^2)
\nonumber\\
&
+128a^6\big(
23+56a_0^4+56a_1^4+40m_3^2
-16a_0^2(-5+7a_1^2-7m_3^2)
+16a_1^2(5+7m_3^2)
\big)
\nonumber\\
&
-(4a_1^2-1)\big(
-7-20m_3^2+a_1^2(-68+464m_3^2)
\big)
\nonumber\\
&
+8a_0^2\big(
-5+68m_3^2+a_1^2(-68+464m_3^2)
\big)
\nonumber\\
&
-96a^4\big(
9+20m_3^2-8a_1^2(-5+2m_3^2)
+a_0^4(-8+96m_3^2)+a_1^4(-8+96m_3^2)
\nonumber\\
&
-8a_0^2(-5+2m_3^2+a_1^2(-2+24m_3^2))
\big)
\nonumber\\
&
-4a^2\big(
-31-80m_3^2+32a_1^2(-5+27m_3^2)
+16a_0^4(27+232m_3^2)
\nonumber\\
&
+16a_1^4(27+232m_3^2)
-32a_0^2\big(
5-27m_3^2+a_1^2(27+232m_3^2)
\big)
\big)
\Big]\label{eq:Fseries}
\end{align}
and

\begin{align}
a&=\frac{1}{2}\sqrt{1-4u}
+\frac{(a_0^2-a_1^2+u)m_3}{2\sqrt{1-4u}\,u}L
\nonumber\\
&+\frac{L^2}{8(1-4u)^{3/2}u^3(3+4u)}
\Big[
a_0^4\big(-12u^3+3m_3^2-5um_3^2+u^2(3-60m_3^2)\big)
\nonumber\\
&
+a_1^4\big(-12u^3+3m_3^2-5um_3^2+u^2(3-60m_3^2)\big)
+u^3\big(-1+4u^2-5m_3^2+u(3-12m_3^2)\big)
\nonumber\\
&
+2a_1^2u\big(-4u^3-3m_3^2+17um_3^2+u^2(1+12m_3^2)\big)
\nonumber\\
&
+2a_0^2\Big[
u\big(-4u^3+3m_3^2-11um_3^2+u^2(1-36m_3^2)\big)
+a_1^2\big(12u^3-3m_3^2+5um_3^2+u^2(-3+60m_3^2)\big)
\Big]
\Big]
\nonumber\\
&+\frac{m_3L^3}{16(1-4u)^{5/2}u^5(2+u)(3+4u)^2}
\Big[
-u^5(2+u)\big(-5+32u^3-34m_3^2+u(2-80m_3^2)
-32u^2(-2+5m_3^2)\big)
\nonumber\\
&
+a_0^6\big(
1120u^6+18m_3^2-51um_3^2+u^2(18-430m_3^2)
+1120u^5(1+3m_3^2)
\nonumber\\
&
+14u^4(-19+360m_3^2)+u^3(-93+490m_3^2)
\big)
\nonumber\\
&
-a_1^6\big(
1120u^6+18m_3^2-51um_3^2+u^2(18-430m_3^2)
+1120u^5(1+3m_3^2)
\nonumber\\
&
+14u^4(-19+360m_3^2)+u^3(-93+490m_3^2)
\big)
\nonumber\\
&
+a_1^2u^2\big(
96u^6-36m_3^2+u^4(262-1520m_3^2)
-96u^5(-6+5m_3^2)
\nonumber\\
&
+6u(1+46m_3^2)-4u^2(11+68m_3^2)
-u^3(23+2342m_3^2)
\big)
\nonumber\\
&
+a_1^4u\big(
-480u^6+54m_3^2-297um_3^2+u^2(6-546m_3^2)
+160u^5(1+7m_3^2)
\nonumber\\
&
+2u^4(89+3080m_3^2)+u^3(-71+3598m_3^2)
\big)
\nonumber\\
&
+a_0^4\Big[
-3a_1^2\big(
1120u^6+18m_3^2-51um_3^2+u^2(18-430m_3^2)
+1120u^5(1+3m_3^2)
\nonumber\\
&
+14u^4(-19+360m_3^2)+u^3(-93+490m_3^2)
\big)
\nonumber\\
&
+u\big(
1440u^6+54m_3^2-225um_3^2+u^2(30-918m_3^2)
+160u^5(11+35m_3^2)
\nonumber\\
&
+7u^3(-25+362m_3^2)+10u^4(-31+1064m_3^2)
\big)
\Big]
\nonumber\\
&
+a_0^2\Big[
3a_1^4\big(
1120u^6+18m_3^2-51um_3^2+u^2(18-430m_3^2)
+1120u^5(1+3m_3^2)
\nonumber\\
&
+14u^4(-19+360m_3^2)+u^3(-93+490m_3^2)
\big)
\nonumber\\
&
-6a_1^2u(2+u)\big(
160u^5+9m_3^2-48um_3^2+1120u^4m_3^2
+u^2(3-98m_3^2)
\nonumber\\
&
+u^3(-22+560m_3^2)
\big)
\nonumber\\
&
+u^2\big(
288u^6+36m_3^2-44u^2(-1+5m_3^2)
-6u(1+34m_3^2)+32u^5(4+75m_3^2)
\nonumber\\
&
+u^3(7+2078m_3^2)+u^4(-398+5360m_3^2)
\big)
\Big]
\Big].
\label{eq:a_series}
\end{align}

\section{Resummation of the $a$ period}\label{app:period_resummation}

As we have derived in subsection~\ref{sec:IntermediateRegion}, the proper identification of the scaling dimension of the operator perturbing the Schwarzian quantum mechanics is $\Delta=\frac12+a$. However, as one can see from \cref{eq:a_series}, the series expansion for $a$ obtained by solving the Matone relation~\cref{eq:Matonerelation} iteratively shows poles at the already discussed values $u_n=\frac14-\frac{n^2}4$. In this appendix, we show that computing an invariant of the differential equation built from $a$ and truncating it consistently results in a pole-free quantity. This can then be inverted to extract a resummed, pole-free expression for $a$, that makes the identification of the scaling dimension more robust. This is analogous to how the poles cancel when truncating consistently the connection coefficients as shown in appendix~\ref{appendix:CancellationPoles}. In particular, we start from the series expansion for $a$ truncated at a given order $N$:
\begin{equation}
    a_N(u,L)=b(u)+\sum_{n=1}^Na_n(u)L^n,\qquad b(u)=\sqrt{\frac14-u}.
\end{equation}

From this quantity we compute 
\begin{equation}
    \mathcal{C}_N(u,L)=\left.\cos\qty(2\pi a_N\qty(u,L))\right\vert_{L^N},
\end{equation}
where $\vert_{L^N}$ means truncation at order $L^N$. We have checked explicitly that this quantity $\mathcal{C}_N$ has no poles at $u_n$ for $n=1,\ldots,5$ up to order $N=6$. Having obtained this regular expression, we then obtain the resummed expression for $a$ by inverting the cosine
\begin{equation}
    a_{\rm{res}}=\frac j2\pm\frac1{2\pi}\arccos\qty(\qty(-1)^j\mathcal{C}_N),\qquad j\in\mathbb Z.
    \label{eq:cosine_period_invariant}
\end{equation}

The integer $j$ and sign are then fixed by comparing with the series expansion for $a$ in a region in which it is regular. We now show numerical checks of this resummed expression against two numerical methods: direct integration of the monodromy and a continued fraction method.

\subsection{Direct integration of the monodromy}

In order to test the monodromy reconstruction, we directly integrate
the confluent Heun equation in normal form
\begin{equation}
\psi''(z)+V(z)\psi(z)=0
\end{equation}
around a closed contour enclosing the two singularities
at $z=0$ and $z=1$. Introducing a fundamental matrix $Y$, we solve numerically
\begin{equation}
\frac{dY}{dt}
=
z'(t)
\begin{pmatrix}
0&1\\
-V(z(t))&0
\end{pmatrix}Y,
\qquad
Y(0)=I,
\qquad
z(t)=\frac12+Re^{it},
\qquad
0\leq t\leq2\pi.
\label{eq:numerical_monodromy_system}
\end{equation}

The resulting monodromy matrix is $\mathsf M=Y(2\pi)$.
With the trace convention calibrated against the zero-instanton
limit, the numerical invariant is
\begin{equation}
\mathcal C_{\rm num}
=
-\frac12\operatorname{Tr}\mathsf M.
\label{eq:numerical_cosine_invariant}
\end{equation}

We use contour radii $R=3/4$ and $R=1$, and monitor both their
agreement and the determinant condition $\det\mathsf M=1$.

\subsection{Continued-fraction determination of the period}

We independently compute $a$ using the continued-fraction
construction derived in \cite{Lisovyy_2021}. This construction is a generalisation for arbitrary parameters of the confluent Heun equation of the known MST continued fraction method that computes the renormalised angular momentum in the Kerr setup~\cite{Mano_1996,10.1143/PTP.113.1165}. The connection of the renormalised angular momentum to monodromy eigenvalues was established explicitly in~\cite{Nasipak_2025}. The Floquet exponent $\omega_{\mathrm F}$ used in \cite{Lisovyy_2021} is related to our $a$-period by
\begin{equation}
    a=\omega_{\mathrm F}-a_0-a_1+\frac12.
\end{equation}

Therefore, combining this matching with the two-sided
expansion\\ $\phi(z)=\sum_{n\in\mathbb Z}c_nz^{n+\omega_{\mathrm F}}$,
we obtain
\begin{equation}
    \psi(z)
    =e^{Lz/2}z^{\frac12-a_0}(z-1)^{\frac12-a_1}\phi(z)
    =e^{Lz/2}z^{a+a_1}(z-1)^{\frac12-a_1}
      \sum_{n\in\mathbb Z}c_nz^n.
\end{equation}

The monodromy multiplier around both finite singularities is
therefore $-e^{2\pi i a}$, consistently with our convention. Substituting this into \cref{eq:confluentHeunCFTparam} gives the relation
\begin{equation}
    A_nc_{n+1}+B_nc_n+D_nc_{n-1}=0,
\end{equation}
where
\begin{align}
    A_n&=-\left[\left(n+a+a_1+\frac12\right)^2-a_0^2\right],\\
    B_n&=(n+a)^2+u-\frac14-L(n+a+a_1+m_3),\\
    D_n&=L\left(n+a-\frac12+m_3\right).
\end{align}

Evaluating the positive and negative tails as
continued fractions and matching them at $n=0$ yields
\begin{equation}
    B_0
    -\cfrac{A_0D_1}{B_1-\cfrac{A_1D_2}{B_2-\cdots}}
    -\cfrac{D_0A_{-1}}{B_{-1}
       -\cfrac{D_{-1}A_{-2}}{B_{-2}-\cdots}}
    =0.
\end{equation}

At fixed physical parameters of the BH and perturbation, this equation is solved numerically
for $a_{\mathrm{CF}}$, without any extra expansion in
$L$. Its $L=0$ limit reproduces $a^2=\frac14-u$. Convergence is checked by increasing the continued-fraction depth
and varying the matching index. The initial root is selected using
the perturbative period and subsequent roots are tracked independently
of the cosine reconstruction. Agreement of
$\cos(2\pi a_{\mathrm{CF}})$ tests the invariant, while agreement
of the periods themselves additionally tests the sheet choice.

\begin{figure}
    \centering\includegraphics[width=.85\linewidth]{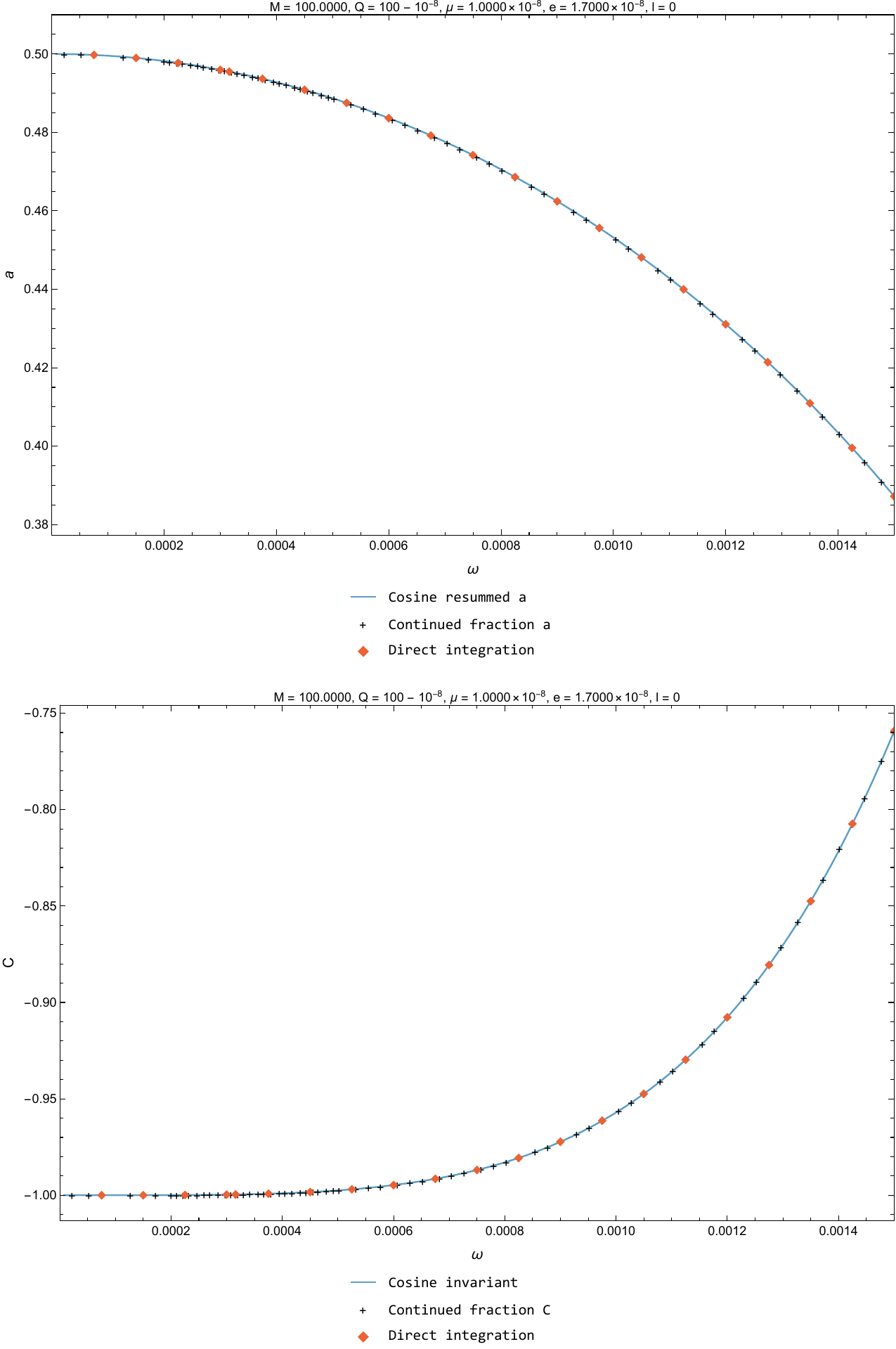}
    \caption{Comparison of the cosine resummed $a$-period (top) and the monodromy invariant $\mathcal{C}=\cos\qty(2\pi a)$ (bottom), both computed at six instantons, against the direct integration and continued-fraction results. Same numerical values as in Figure~\ref{fig:RN_greybody_varyingIN}.}
    \label{fig:a_and_C_numerical_comparison}
\end{figure}

As we see from figure~\ref{fig:a_and_C_numerical_comparison}, the resummed expression for $a$ perfectly agrees with both the direct numerical integration and the continued fraction results. We plot only the real part of $a$ because we stop the plotting before the frequency at which it becomes complex, and so, its imaginary part remains exactly zero.

\FloatBarrier

\bibliographystyle{JHEP}
\bibliography{biblio}

@article{Arnaudo:2025btb,
    author = "Arnaudo, Paolo and Bonelli, Giulio and Tanzini, Alessandro",
    title = "{One loop corrections to the thermodynamics of near-extremal Kerr-(A)dS black holes from Heun equation}",
    eprint = "2506.08959",
    archivePrefix = "arXiv",
    primaryClass = "hep-th",
    doi = "10.1007/JHEP12(2025)018",
    journal = "JHEP",
    volume = "12",
    pages = "018",
    year = "2025"
}

@article{Hawking:1975vcx,
    author = "Hawking, S. W.",
    editor = "Gibbons, G. W. and Hawking, S. W.",
    title = "{Particle Creation by Black Holes}",
    doi = "10.1007/BF02345020",
    journal = "Commun. Math. Phys.",
    volume = "43",
    pages = "199--220",
    year = "1975",
    note = "[Erratum: Commun.Math.Phys. 46, 206 (1976)]"
}

@article{Batic:2007it,
    author = "Batic, D. and Schmid, H.",
    title = "{Heun equation, Teukolsky equation, and type-D metrics}",
    eprint = "gr-qc/0701064",
    archivePrefix = "arXiv",
    doi = "10.1063/1.2720277",
    journal = "J. Math. Phys.",
    volume = "48",
    pages = "042502",
    year = "2007"
}

@article{Maulik:2024dwq,
    author = "Maulik, Sabyasachi and Pando Zayas, Leopoldo A. and Ray, Augniva and Zhang, Jingchao",
    title = "{Universality in logarithmic temperature corrections to near-extremal rotating black hole thermodynamics in various dimensions}",
    eprint = "2401.16507",
    archivePrefix = "arXiv",
    primaryClass = "hep-th",
    reportNumber = "LCTP-24-01",
    doi = "10.1007/JHEP06(2024)034",
    journal = "JHEP",
    volume = "06",
    pages = "034",
    year = "2024"
}

@article{Ivanov:2024sds,
    author = "Ivanov, Mikhail M. and Li, Yue-Zhou and Parra-Martinez, Julio and Zhou, Zihan",
    title = "{Gravitational Raman Scattering in Effective Field Theory: A Scalar Tidal Matching at O(G3)}",
    eprint = "2401.08752",
    archivePrefix = "arXiv",
    primaryClass = "hep-th",
    reportNumber = "MIT-CTP/5664",
    doi = "10.1103/PhysRevLett.132.131401",
    journal = "Phys. Rev. Lett.",
    volume = "132",
    number = "13",
    pages = "131401",
    year = "2024",
    note = "[Erratum: Phys.Rev.Lett. 134, 159901 (2025)]"
}

@article{Ivanov:2025ozg,
    author = "Ivanov, Mikhail M. and Li, Yue-Zhou and Parra-Martinez, Julio and Zhou, Zihan",
    title = "{Resummation of Universal Tails in Gravitational Waveforms}",
    eprint = "2504.07862",
    archivePrefix = "arXiv",
    primaryClass = "hep-th",
    reportNumber = "MIT-CTP/5863",
    doi = "10.1103/jzd1-qzkt",
    journal = "Phys. Rev. Lett.",
    volume = "135",
    number = "14",
    pages = "141401",
    year = "2025"
}

@article{Bonelli:2021uvf,
    author = "Bonelli, Giulio and Iossa, Cristoforo and Lichtig, Daniel Panea and Tanzini, Alessandro",
    title = "{Exact solution of Kerr black hole perturbations via CFT2 and instanton counting: Greybody factor, quasinormal modes, and Love numbers}",
    eprint = "2105.04483",
    archivePrefix = "arXiv",
    primaryClass = "hep-th",
    doi = "10.1103/PhysRevD.105.044047",
    journal = "Phys. Rev. D",
    volume = "105",
    number = "4",
    pages = "044047",
    year = "2022"
}

@misc{aminov2020blackholequasinormalmodes,
      title={Black Hole Quasinormal Modes and Seiberg-Witten Theory}, 
      author={Gleb Aminov and Alba Grassi and Yasuyuki Hatsuda},
      year={2020},
      eprint={2006.06111},
      archivePrefix={arXiv},
      primaryClass={hep-th},
      url={https://arxiv.org/abs/2006.06111}, 
}

@article{Bianchi_2022,
   title="{More on the SW-QNM correspondence}",
   volume={2022},
   ISSN={1029-8479},
   url={http://dx.doi.org/10.1007/JHEP01(2022)024},
   DOI={10.1007/jhep01(2022)024},
   number={1},
   journal={Journal of High Energy Physics},
   publisher={Springer Science and Business Media LLC},
   author={Bianchi, Massimo and Consoli, Dario and Grillo, Alfredo and Morales, Josè Francisco},
   year={2022},
   month=jan }

@misc{rakic2025evaporationnearextremalblackholes,
      title={The evaporation of near-extremal black holes through charged particle emission}, 
      author={Ilija Rakic},
      year={2025},
      eprint={2512.18895},
      archivePrefix={arXiv},
      primaryClass={hep-th},
      url={https://arxiv.org/abs/2512.18895}, 
}

@article{Arnaudo:2024rhv,
    author = "Arnaudo, Paolo and Bonelli, Giulio and Tanzini, Alessandro",
    title = "{One loop effective actions in Kerr-(A)dS black holes}",
    eprint = "2405.13830",
    archivePrefix = "arXiv",
    primaryClass = "hep-th",
    doi = "10.1103/PhysRevD.110.106006",
    journal = "Phys. Rev. D",
    volume = "110",
    number = "10",
    pages = "106006",
    year = "2024"
}

@article{Arnaudo:2024bbd,
    author = "Arnaudo, Paolo and Bonelli, Giulio and Tanzini, Alessandro",
    title = "{One-Loop Corrections to Near-Extremal Kerr Thermodynamics from Semiclassical Virasoro Blocks}",
    eprint = "2412.16057",
    archivePrefix = "arXiv",
    primaryClass = "hep-th",
    doi = "10.1103/cd6l-bl2s",
    journal = "Phys. Rev. Lett.",
    volume = "134",
    number = "25",
    pages = "251401",
    year = "2025"
}

@article{Emparan:2025sao,
    author = "Emparan, Roberto",
    title = "{Quantum cross-section of near-extremal black holes}",
    eprint = "2501.17470",
    archivePrefix = "arXiv",
    primaryClass = "hep-th",
    doi = "10.1007/JHEP04(2025)122",
    journal = "JHEP",
    volume = "04",
    pages = "122",
    year = "2025"
}

@article{Emparan:2025qqf,
    author = "Emparan, Roberto and Trezzi, Stefano",
    title = "{Quantum transparency of near-extremal black holes}",
    eprint = "2507.03398",
    archivePrefix = "arXiv",
    primaryClass = "hep-th",
    doi = "10.1007/JHEP10(2025)023",
    journal = "JHEP",
    volume = "10",
    pages = "023",
    year = "2025"
}

@article{Yang_2019,
   title={The quantum gravity dynamics of near extremal black holes},
   volume={2019},
   ISSN={1029-8479},
   url={http://dx.doi.org/10.1007/JHEP05(2019)205},
   DOI={10.1007/jhep05(2019)205},
   number={5},
   journal={Journal of High Energy Physics},
   publisher={Springer Science and Business Media LLC},
   author={Yang, Zhenbin},
   year={2019},
   month=May }

@article{Chen_2017,
   title={Pair production in near extremal Kerr-Newman black holes},
   volume={95},
   ISSN={2470-0029},
   url={http://dx.doi.org/10.1103/PhysRevD.95.044043},
   DOI={10.1103/physrevd.95.044043},
   number={4},
   journal={Physical Review D},
   publisher={American Physical Society (APS)},
   author={Chen, Chiang-Mei and Kim, Sang Pyo and Sun, Jia-Rui and Tang, Fu-Yi},
   year={2017},
   month=Feb }

@article{Pioline:2005pf,
  author        = {Pioline, Boris and Troost, Jan},
  title         = {Schwinger Pair Production in {AdS$_2$}},
  journal       = {JHEP},
  volume        = {03},
  year          = {2005},
  pages         = {043},
  doi           = {10.1088/1126-6708/2005/03/043},
  eprint        = {hep-th/0501169},
  archivePrefix = {arXiv}
}

@article{Maulik:2025hax,
    author = "Maulik, Sabyasachi and Meng, Xin and Pando Zayas, Leopoldo A.",
    title = "{Quantum-corrected Hawking radiation from near-extremal Kerr-Newman black holes}",
    eprint = "2501.08252",
    archivePrefix = "arXiv",
    primaryClass = "hep-th",
    reportNumber = "LCTP-24-22",
    doi = "10.1007/JHEP02(2026)205",
    journal = "JHEP",
    volume = "02",
    pages = "205",
    year = "2026"
}

@article{Betzios:2025sct,
    author = "Betzios, Panos and Papadoulaki, Olga and Zhou, Yanjun",
    title = "{Near-extremal quantum cross-section for charged fields and superradiance}",
    eprint = "2507.13896",
    archivePrefix = "arXiv",
    primaryClass = "hep-th",
    doi = "10.1007/JHEP11(2025)114",
    journal = "JHEP",
    volume = "11",
    pages = "114",
    year = "2025"
}

@misc{brown2024evaporationchargedblackholes,
      title={The evaporation of charged black holes}, 
      author={Adam R. Brown and Luca V. Iliesiu and Geoff Penington and Mykhaylo Usatyuk},
      year={2024},
      eprint={2411.03447},
      archivePrefix={arXiv},
      primaryClass={hep-th},
      url={https://arxiv.org/abs/2411.03447}, 
}

@article{Bonelli:2022ten,
    author = "Bonelli, Giulio and Iossa, Cristoforo and Panea Lichtig, Daniel and Tanzini, Alessandro",
    title = "{Irregular Liouville Correlators and Connection Formulae for Heun Functions}",
    eprint = "2201.04491",
    archivePrefix = "arXiv",
    primaryClass = "hep-th",
    doi = "10.1007/s00220-022-04497-5",
    journal = "Commun. Math. Phys.",
    volume = "397",
    number = "2",
    pages = "635--727",
    year = "2023"
}

@article{Iliesiu_2021,
   title={The statistical mechanics of near-extremal black holes},
   volume={2021},
   ISSN={1029-8479},
   url={http://dx.doi.org/10.1007/JHEP05(2021)145},
   DOI={10.1007/jhep05(2021)145},
   number={5},
   journal={Journal of High Energy Physics},
   publisher={Springer Science and Business Media LLC},
   author={Iliesiu, Luca V. and Turiaci, Gustavo J.},
   year={2021},
   month=May }

@article{Bautista:2023sdf,
    author = "Bautista, Yilber Fabian and Bonelli, Giulio and Iossa, Cristoforo and Tanzini, Alessandro and Zhou, Zihan",
    title = "{Black hole perturbation theory meets CFT2: Kerr-Compton amplitudes from Nekrasov-Shatashvili functions}",
    eprint = "2312.05965",
    archivePrefix = "arXiv",
    primaryClass = "hep-th",
    doi = "10.1103/PhysRevD.109.084071",
    journal = "Phys. Rev. D",
    volume = "109",
    number = "8",
    pages = "084071",
    year = "2024"
}

@article{Gorsky_2018,
   title={Bands and gaps in Nekrasov partition function},
   volume={2018},
   ISSN={1029-8479},
   url={http://dx.doi.org/10.1007/JHEP01(2018)133},
   DOI={10.1007/jhep01(2018)133},
   number={1},
   journal={Journal of High Energy Physics},
   publisher={Springer Science and Business Media LLC},
   author={Gorsky, A. and Milekhin, A. and Sopenko, N.},
   year={2018},
   month=Jan }

@misc{nekrasov2002seibergwittenprepotentialinstantoncounting,
      title={Seiberg-Witten Prepotential From Instanton Counting}, 
      author={Nikita A. Nekrasov},
      year={2002},
      eprint={hep-th/0206161},
      archivePrefix={arXiv},
      primaryClass={hep-th},
      url={https://arxiv.org/abs/hep-th/0206161}, 
}

@article{Bredberg_2010,
   title={Black hole superradiance from Kerr/CFT},
   volume={2010},
   ISSN={1029-8479},
   url={http://dx.doi.org/10.1007/JHEP04(2010)019},
   DOI={10.1007/jhep04(2010)019},
   number={4},
   journal={Journal of High Energy Physics},
   publisher={Springer Science and Business Media LLC},
   author={Bredberg, Irene and Hartman, Thomas and Song, Wei and Strominger, Andrew},
   year={2010},
   month=Apr }

@article{Nasipak_2025,
   title={Connecting scattering, monodromy, and MST’s renormalized angular momentum for the Teukolsky equation in Kerr spacetime},
   volume={42},
   ISSN={1361-6382},
   url={http://dx.doi.org/10.1088/1361-6382/adf0df},
   DOI={10.1088/1361-6382/adf0df},
   number={16},
   journal={Classical and Quantum Gravity},
   publisher={IOP Publishing},
   author={Nasipak, Zachary},
   year={2025},
   month=Aug, pages={165001} }

@article{Huang_2016,
   title={Superradiantly stable non-extremal Reissner–Nordström black holes},
   volume={76},
   ISSN={1434-6052},
   url={http://dx.doi.org/10.1140/epjc/s10052-016-4157-y},
   DOI={10.1140/epjc/s10052-016-4157-y},
   number={6},
   journal={The European Physical Journal C},
   publisher={Springer Science and Business Media LLC},
   author={Huang, Jia-Hui and Mai, Zhan-Feng},
   year={2016},
   month={06}}

@article{Lisovyy_2021,
   title={Accessory parameters in confluent Heun equations and classical irregular conformal blocks},
   volume={111},
   ISSN={1573-0530},
   url={http://dx.doi.org/10.1007/s11005-021-01400-6},
   DOI={10.1007/s11005-021-01400-6},
   number={6},
   journal={Letters in Mathematical Physics},
   publisher={Springer Science and Business Media LLC},
   author={Lisovyy, O. and Naidiuk, A.},
   year={2021},
   month=Nov }

@article{Mano_1996,
   title={Analytic Solutions of the Teukolsky Equation and Their Low Frequency Expansions},
   volume={95},
   ISSN={1347-4081},
   url={http://dx.doi.org/10.1143/PTP.95.1079},
   DOI={10.1143/ptp.95.1079},
   number={6},
   journal={Progress of Theoretical Physics},
   publisher={Oxford University Press (OUP)},
   author={Mano, S. and Suzuki, H. and Takasugi, E.},
   year={1996},
   month={06}}

@article{10.1143/PTP.113.1165,
    author = {Fujita, Ryuichi and Tagoshi, Hideyuki},
    title = {New Numerical Methods to Evaluate Homogeneous Solutions of the Teukolsky Equation. II: — Solutions of the Continued Fraction Equation —},
    journal = {Progress of Theoretical Physics},
    volume = {113},
    number = {6},
    pages = {1165-1182},
    year = {2005},
    month = {06},
    issn = {0033-068X},
    doi = {10.1143/PTP.113.1165},
    url = {https://doi.org/10.1143/PTP.113.1165},
    eprint = {https://academic.oup.com/ptp/article-pdf/113/6/1165/5285582/113-6-1165.pdf},
}

@misc{BreenMontagnonTaylorWinstanley2026Modes,
  author = {Breen, Cormac and Montagnon, George and Taylor, Peter and Winstanley, Elizabeth},
  title = {Quantum effects of charged massive scalar fields on charged black hole space-times},
  year = {2026},
  eprint = {2608.19359},
  archivePrefix = {arXiv},
  primaryClass = {hep-th},
  url = {https://arxiv.org/abs/2608.19359}
}

@article{Faulkner_2011,
   title={Integrating out geometry: holographic Wilsonian RG and the membrane paradigm},
   volume={2011},
   ISSN={1029-8479},
   url={http://dx.doi.org/10.1007/JHEP08(2011)051},
   DOI={10.1007/jhep08(2011)051},
   number={8},
   journal={Journal of High Energy Physics},
   publisher={Springer Science and Business Media LLC},
   author={Faulkner, Thomas and Liu, Hong and Rangamani, Mukund},
   year={2011},
   month=Aug }

@misc{maldacena2016conformalsymmetrybreakingdimensional,
      title={Conformal symmetry and its breaking in two dimensional Nearly Anti-de-Sitter space}, 
      author={Juan Maldacena and Douglas Stanford and Zhenbin Yang},
      year={2016},
      eprint={1606.01857},
      archivePrefix={arXiv},
      primaryClass={hep-th},
      url={https://arxiv.org/abs/1606.01857}, 
}

@inproceedings{NEKRASOV_2010,
   title={QUANTIZATION OF INTEGRABLE SYSTEMS AND FOUR DIMENSIONAL GAUGE THEORIES},
   url={http://dx.doi.org/10.1142/9789814304634_0015},
   DOI={10.1142/9789814304634_0015},
   booktitle={XVIth International Congress on Mathematical Physics},
   publisher={WORLD SCIENTIFIC},
   author={NEKRASOV, NIKITA A. and SHATASHVILI, SAMSON L.},
   year={2010},
   month=Mar, pages={265–289} }

@misc{Rakic:2026bev,
    author = "Rakic, Ilija",
    title = "{Revisiting pair creation and vacuum decay of large charged black holes}",
    eprint = "2612.04744",
    archivePrefix = "arXiv",
    primaryClass = "hep-th",
    month = "12",
    year = "2026"
}

@article{Konoplya:2026qql,
    author = "Konoplya, Roman A. and Zhidenko, Alexander",
    title = "{Grey-body factors of black holes$^{*}$}",
    eprint = "2610.24356",
    archivePrefix = "arXiv",
    primaryClass = "gr-qc",
    doi = "10.1088/1361-6633/aeb557",
    journal = "Rept. Prog. Phys.",
    volume = "89",
    number = "11",
    pages = "116901",
    year = "2026"
}

@misc{Emparan:2026glk,
    author = "Emparan, Roberto and Murthy, Sameer and Trezzi, Stefano",
    title = "{The Relaxation of Quantum Near-Extremal Black Holes. (I) Microcanonical States, Pruning of Quasinormal Modes, and the Aretakis Instability}",
    eprint = "2611.31459",
    archivePrefix = "arXiv",
    primaryClass = "hep-th",
    month = "11",
    year = "2026"
}

@article{Luo:2026epp,
    author = "Luo, Shu and Pando Zayas, Leopoldo A.",
    title = "{Quantum-corrected evaporation and absorption cross-section of near-extremal rotating black holes}",
    eprint = "2601.06720",
    archivePrefix = "arXiv",
    primaryClass = "hep-th",
    reportNumber = "LITP-25-14",
    doi = "10.1007/JHEP05(2026)194",
    journal = "JHEP",
    volume = "05",
    pages = "194",
    year = "2026"
}

@article{RNLogT2023BS,
  author = {Banerjee, Nabamita and Saha, Muktajyoti},
  title = {Revisiting Leading Quantum Corrections to Near Extremal Black Hole Thermodynamics},
  year = {2023}, eprint = {2303.12415}, archivePrefix = {arXiv}, primaryClass = {hep-th}
}

@article{RNLogT2023BSS,
  author = {Banerjee, Nabamita and Saha, Muktajyoti and Srinivasan, Suthanth},
  title = {Logarithmic corrections for near-extremal black holes},
  year = {2023}, eprint = {2311.09595}, archivePrefix = {arXiv}, primaryClass = {hep-th}
}

@article{LogTIMT,
  author = {Iliesiu, Luca V. and Murthy, Sameer and Turiaci, Gustavo J.},
  title = {{Revisiting the Logarithmic Corrections to the Black Hole Entropy}},
  year = {2022}, eprint = {2209.13608}, archivePrefix = {arXiv}
}

@article{LogTKSST,
  author = {Kapec, Daniel and Sheta, Ahmed and Strominger, Andrew and Toldo, Chiara},
  title = {{Logarithmic Corrections to Kerr Thermodynamics}},
  year = {2023}, eprint = {2310.00848}, archivePrefix = {arXiv}
}

@article{LogTRRT,
  author = {Rakic, I. and Rangamani, M. and Turiaci, G. J.},
  title = {{Thermodynamics of the near-extremal Kerr spacetime}},
  year = {2023}, eprint = {2310.04532}, archivePrefix = {arXiv}
}

@article{LogTKLT,
  author = {Kapec, D. and Law, Y. T. A. and Toldo, C.},
  title = {{Quasinormal Corrections to Near-Extremal Black Hole Thermodynamics}},
  year = {2024}, eprint = {2409.14928}, archivePrefix = {arXiv}
}

@article{LogTKMRRT,
  author = {Kolanowski, M. and Marolf, D. and Rakic, I. and Rangamani, M. and Turiaci, G. J.},
  title = {{Looking at extremal black holes from very far away}},
  year = {2024}, eprint = {2409.16248}, archivePrefix = {arXiv}
}

@article{LogTMMMR,
  author = {Maulik, S. and Mitra, A. and Mukherjee, D. and Ray, A.},
  title = {{Logarithmic corrections to near-extremal entropy of charged de Sitter black holes}},
  year = {2025}, eprint = {2503.08617}, archivePrefix = {arXiv}
}

@article{LogTBCST,
  author = {Blacker, M. J. and Castro, A. and Sybesma, W. and Toldo, C.},
  title = {{Quantum corrections to the path integral of near extremal de Sitter black holes}},
  year = {2025}, eprint = {2503.14623}, archivePrefix = {arXiv}
}

@article{BFMT2003,
  author = {Bruzzo, Ugo and Fucito, Francesco and Morales, Jose F. and Tanzini, Alessandro},
  title = {Multi-instanton calculus and equivariant cohomology},
  journal = {JHEP}, volume = {05}, pages = {054}, year = {2003},
  doi = {10.1088/1126-6708/2003/05/054}, eprint = {hep-th/0211108}, archivePrefix = {arXiv}
}

@article{ABTNekrasovConvergence,
  author = {Arnaudo, Paolo and Bonelli, Giulio and Tanzini, Alessandro},
  title = {On the Convergence of {Nekrasov} Functions},
  journal = {Annales Henri Poincar\'e}, doi = {10.1007/s00023-023-01349-3},
  eprint = {2212.06741}, archivePrefix = {arXiv}, primaryClass = {hep-th}
}

\end{document}